\documentclass[11pt,a4paper]{article}

\usepackage[utf8]{inputenc}
\usepackage[T1]{fontenc}
\usepackage{lmodern}
\usepackage{textcomp}
\usepackage{amsmath,amssymb}
\usepackage[margin=2cm]{geometry}
\usepackage{setspace}
\usepackage{graphicx}
\setkeys{Gin}{keepaspectratio}   
\usepackage{array,calc}
\usepackage{longtable,booktabs}
\usepackage{colortbl}                
\definecolor{tablestripe}{gray}{0.93}
\usepackage{etoolbox}
\usepackage[font=small,labelfont=bf]{caption}
\usepackage[numbers,sort&compress]{natbib}
\usepackage[hidelinks]{hyperref}
\usepackage{xurl}
\usepackage{authblk}
\usepackage{fancyhdr}
\fancypagestyle{firstpage}{%
  \fancyhf{}
  \fancyfoot[L]{\small Preprint}
  \fancyfoot[C]{\small\thepage}
  \fancyfoot[R]{\small\href{mailto:alejandro.martinezcava@upm.es}{alejandro.martinezcava@upm.es}}}

\AtBeginEnvironment{longtable}{\singlespacing\footnotesize}
\providecommand{\tightlist}{\setlength{\itemsep}{0pt}\setlength{\parskip}{0pt}}

\DeclareUnicodeCharacter{00B5}{\textmu{}}
\DeclareUnicodeCharacter{03BC}{\ensuremath{\mu}}
\DeclareUnicodeCharacter{2010}{-}
\DeclareUnicodeCharacter{2082}{\textsubscript{2}}
\DeclareUnicodeCharacter{2212}{\ensuremath{-}}
\DeclareUnicodeCharacter{2248}{\ensuremath{\approx}}

\title{Aeroelastic Similarity of Light Flexible Structures in Martian Surface Wind: Response, Failure Modes and a Path to Design Loads}
\author[1]{Alejandro Martínez-Cava}
\author[1]{Sebastián Franchini}
\affil[1]{Instituto Universitario ``Ignacio Da Riva'' (IDR/UPM),
            Universidad Politécnica de Madrid, Plaza Cardenal Cisneros, 3,
            Madrid, 28040, Spain}
\date{October 9, 2026}

\begin{document}
\maketitle\thispagestyle{firstpage}

\begin{abstract}
Light flexible structures, such as membranes, gossamer blankets, roll-out solar wings and inflatable shelters, will carry much of the area that a sustained presence on Mars requires, yet no study has coupled such a structure to a flow at Martian density. We ask whether an atmosphere sixty times thinner than Earth's makes them safe or merely different, and answer by dimensional analysis of the coupled, incompressible fluid--structure problem. The structural groups are identical on both planets, so the Martian difference lies entirely in the fluid. Air density cancels from the resonant amplitude, because forcing and aerodynamic damping both scale with it: a 60-fold weaker load yields a response only 2.3--4 times smaller as the quality factor rises from 0.91 to 14.6. A structure belongs to this regime when the atmosphere, not its material, sets its damping, a criterion that reads as wet areal mass times natural frequency below 0.88--5.73 kg Hz/m². Membranes, gossamer blankets, roll-out wings and the fan-fold solar arrays of Phoenix and InSight lie inside; the rigid hardware flown so far lies 13--21 times outside. Martian wind cannot fatigue a tensioned membrane in tension, because the alternating stress is the dynamic pressure times the slenderness, whereas fretting at hinges and joints survives and is 2.4 times worse than on Earth; flutter is where the thin atmosphere does buy safety. The analysis yields a transfer rule for terrestrial evidence, a classification of valid and invalid tests, four design decisions of negligible cost, an assessment of the chain from wind statistics to design loads and a research roadmap ordered by dependency. Its open question is how much, and with what sign, a Martian atmosphere damps a light structure at the reduced velocities at which it resonates.
\end{abstract}
\noindent\textbf{Keywords:} Mars; wind engineering; aeroelasticity; dimensional analysis; membrane structures; aerodynamic damping

\hypertarget{introduction}{%
\section{Introduction}\label{introduction}}

A sustained human presence on Mars will multiply the structures exposed to its surface wind and lengthen their exposure. Habitat concepts have moved from 460 surface days \citep{bell_mars_2005} to stays of 5--10 years for a cluster of ten habitat units, each of which carries 3400 m² of photovoltaic cells and a 40 m rotor wind turbine \citep{amini_space-technological_2023}. The habitat shell itself is not where the wind matters. It is a pressure vessel, governed by an internal pressure near 100 kPa against an ambient of about 0.6 kPa \citep{noor_structures_2000, caiazzo_structures_2026}, and the wind pressures computed on it, 5.42 Pa for 30 m/s in a URANS simulation at 0.020 kg/m³ \citep{janabadi_structural_2025} and 6.70 Pa for 25.9 m/s \citep{soureshjani_martian_2022}, lie four orders of magnitude below that load. The argument holds only while internal pressure supplies the stiffness. Membranes that are packed, deploying, partially inflated or unpressurized have far less: a large inflatable may be held by a few pascals, and residual creases lower the effective modulus of a membrane by as much as a hundredfold \citep{schenk_review_2014}, and sublimate-pressurized modules work at 0.1--1 Pa \citep{chandra_modular_2018}, below the roughly 9 Pa dynamic pressure of a 30 m/s wind at 0.020 kg/m³. The structures on which large deployable areas for power, shelter, shading and communication will depend are of this kind, light and flexible, and for them the negligibility of wind cannot be carried over \citep[Sec. 4]{companion_review}.

The fluid that loads them is not the one terrestrial wind engineering is calibrated on. Near the surface the Martian atmosphere is CO₂ at 610--800 Pa and about 210 K, with a density of 0.015--0.020 kg/m³ (Section 2.2), one sixtieth to one eightieth of that of terrestrial air; a 30 m/s wind exerts about 9 Pa of dynamic pressure, against about 550 Pa on Earth. The kinematic viscosity, about \(5.7\times10^{-4}\) m²/s \citep{lenoir_accommodation_2011}, lowers the Reynolds number 35--40-fold, so that surface structures meet the wind at \(\mathrm{Re}\approx10^2\)--\(10^6\) by size. In that range the loads depend on laminar separation and on the state of the boundary layer \citep{lissaman_low-reynolds-number_1983}, and curved bodies the size of a habitat fall in or below the critical range, outside the supercritical flow that terrestrial pressure coefficients assume \citep{ortega_efficient_2019}. The flow remains incompressible (\(\mathrm{M}\lesssim0.13\); Section 2.1). What changes regime is rarefaction. The mean free path, 7.6--9.8 μm at the surface against 0.068 μm in terrestrial air (Section 2.2), leaves the body of a structure a continuum but places the edges of membranes, thin films, fibers and sensing elements in the slip and transitional regimes \citep[Sec. 3]{companion_review}.

The wind input is weaker still. The design speeds in use are record maxima, 23.2, 25.9 and 27.76 m/s at Viking 2, Viking 1 and InSight, combined without return period, gust factor or wind safety factor \citep{soureshjani_martian_2023}, whereas convective vortices dominate the extremes, with gusts of 14--31 m/s at InSight \citep{baker_vortex-dominated_2021} and dust-devil migration speeds of about 44 m/s tracked from orbit, which are not winds at a stated height \citep{bickel_dust_2025}. Models disagree on the annual maximum wind at a single site, 11--19 m/s at Jezero \citep{newman_multi-model_2021}, the turbulence that excites a structure near its natural frequency has only begun to be measured, through the Perseverance microphone \citep{stott_wind_2023}, and no return-period model covers the extreme tail \citep[Sec. 2]{companion_review}.

Terrestrial aeroelasticity offers mechanisms, not magnitudes. Wind-tunnel tests of light membranes agree on the route to instability: vortex shedding locks onto a natural frequency, the vibration amplitude jumps and the damping collapses toward zero, at reduced velocities \(U/(fL)\) of 0.8--1.0 \citep{wu_research_2015}, 1.37 \citep{chen_experimental_2022} and 1.95 \citep{li_flow_2025}, a window rather than a constant. On a closed ETFE saddle the aerodynamic damping fell from 3.43\% to 0.37\% as the wind rose \citep{qin_fluidstructure_2026}, and the models closest to similarity with full-scale structures buffeted instead of locking in \citep{wu_aeroelastic_2023}. All of this was measured in air of 1.2 kg/m³ or denser, where the air is a large part of the dynamics: the added mass of a 10 × 20 m membrane of 2 kg/m² was about four times its own mass \citep{alsofi_evaluation_nodate}, and a membrane vibrates at a lower frequency and with more damping in air than in vacuum \citep{pappa_structural_2003}. At Martian density the aerodynamic Cauchy number \(\mathrm{Ca}_f=\rho_fU^2/E\) is about 60 times smaller for the same structure and speed and the mass ratio \(\mu^*\) about 60 times larger, so none of the terrestrial thresholds, damping values or amplification factors transfers as a number.

The direct evidence is missing. The companion review finds no study that joins a flexible surface structure, a flow at Martian density and two-way coupling \citep[Sec. 7.1]{companion_review}: the fluid--structure work motivated by Mars concerns decelerators tested in air far denser than the Martian surface, with moduli fitted to the measured response \citep{saha_fluid-structure_2023}, the work done at Martian conditions concerns rigid bodies or, at most, a 10 mg wind sensor \citep{murdoch_evaluating_2016, pitre_porous_2019, gunnlaugsson_telltale_2008}, and no facility yet reproduces Martian density and temperature with boundary-layer inflow at the scale of a structure \citep[Secs. 3.3, 5.3]{companion_review}. Intuition fills the gap with a reassuring answer: a load sixty times weaker should give a small response. But the atmosphere does not only load a light structure: it also damps it and adds mass to it, and nothing in the literature says how the three reductions combine. The question is therefore whether an atmosphere sixty times thinner than Earth's makes a light, flexible structure safe, or merely different.

This article answers that question by dimensional analysis of the coupled, incompressible fluid--structure problem, and it is the companion of a review of the literature on which it draws \citep{companion_review}. Section 2 develops the analysis: the governing groups and the central result, the similarity map and the class of structures at risk, and what actually fails such a structure, together with the transfer rule and the tests that follow from it. Section 3 follows the chain from wind statistics to a design load and asks what a Martian building code could inherit from terrestrial practice. Section 4 summarizes the findings and orders the research they call for by dependency. The scope is surface wind engineering; flight, rotors and atmospheric entry, where compressibility matters, lie outside it.

\begin{figure}
\hypertarget{fig:overview}{%
\centering
\includegraphics[width=1\textwidth,height=\textheight]{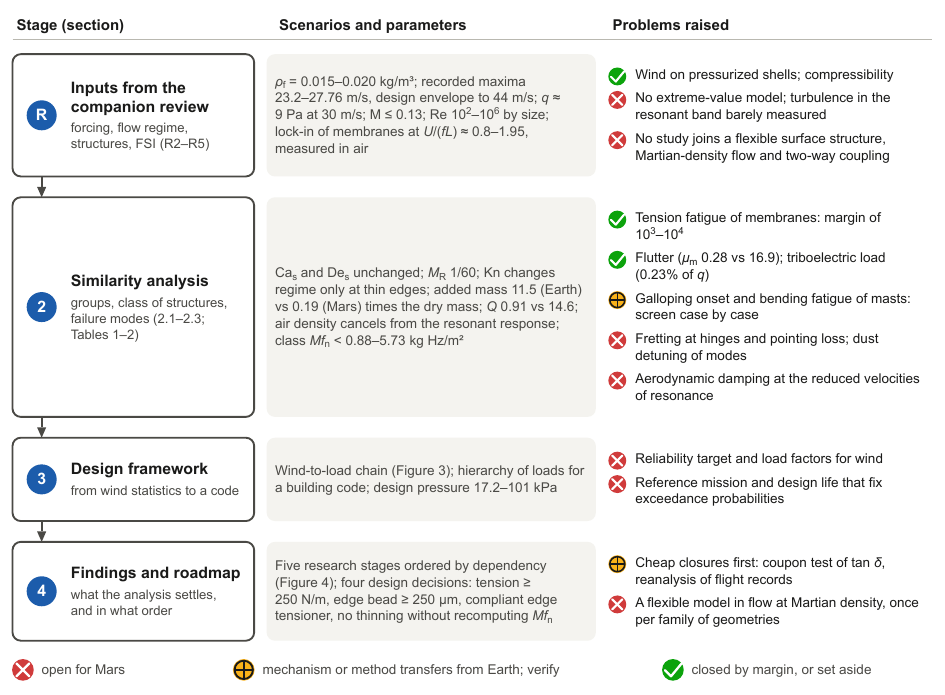}
\caption{Overview of the article and of its inputs from the companion review: the stages of the argument, the scenarios and parameters each stage fixes, and the problems it raises, marked as open for Mars, transferable from Earth with verification, or closed by a margin or set aside. Section numbers prefixed with R refer to the companion review.}\label{fig:overview}
}
\end{figure}

Figure~\ref{fig:overview} places the article within the chain that runs from the atmosphere to a design load. The atmospheric forcing, the flow regime, the structural systems and the terrestrial evidence on fluid--structure interaction are reviewed in the companion paper \citep{companion_review} and enter here as inputs; the stages developed in this article are the similarity analysis (Section 2), the design framework (Section 3) and the findings and roadmap (Section 4). For each stage the figure lists the scenarios and parameters it fixes and the problems it raises, including those that the analysis closes by a margin or sets aside. Two sorting keys run through the analysis, the same with which the companion review organizes the literature \citep[Sec. 1.3]{companion_review}. Table~\ref{tbl:structures} lists the structural families, with the source of their stiffness, the product of wet areal mass and natural frequency \(Mf_n\) with which Section 2.2 decides whether the atmosphere or the material sets their damping, and the wind problems retained or set aside. Table~\ref{tbl:regimes} orders the response regimes by the reduced velocity \(U/(f_nL_c)\), from the gust transient of a stiff structure through lock-in and resonance to quasi-static buffeting and the threshold instabilities, with the damping, mass ratio and added mass that govern each on Earth and on Mars. Both anticipate results derived in Section 2.

\begin{longtable}[]{@{}
  >{\raggedright\arraybackslash}p{(\columnwidth - 8\tabcolsep) * \real{0.25}}
  >{\raggedright\arraybackslash}p{(\columnwidth - 8\tabcolsep) * \real{0.15}}
  >{\raggedright\arraybackslash}p{(\columnwidth - 8\tabcolsep) * \real{0.27}}
  >{\raggedright\arraybackslash}p{(\columnwidth - 8\tabcolsep) * \real{0.24}}
  >{\raggedright\arraybackslash}p{(\columnwidth - 8\tabcolsep) * \real{0.09}}@{}}
\caption{Structural families considered in this article: source of stiffness, position relative to the class boundary of Section 2.2 (wet areal mass times natural frequency, \(Mf_n\), below 0.88--5.73 kg Hz/m²), and the wind problems retained or set aside. Section numbers prefixed with R refer to the companion review \citep{companion_review}.\label{tbl:structures}}\tabularnewline
\toprule
Structure (source of stiffness) & \(Mf_n\) (kg Hz/m²) and class & Wind problems retained & Set aside, and why & Sections \\
\midrule
\endfirsthead
\toprule
Structure (source of stiffness) & \(Mf_n\) (kg Hz/m²) and class & Wind problems retained & Set aside, and why & Sections \\
\midrule
\endhead
Pressurized rigid shell of printed regolith, concrete or basalt (internal pressure, about 100 kPa) & not reported & light appendages (an anti-dust-settling membrane drew 74 of 293 N of drag); uplift and anchorage & wind as a load on the shell: 5.42--6.70 Pa, four orders below the pressure & R1.1, R4.1, 3.2 \\
\rowcolor{tablestripe}Fully pressurized inflatable habitat, tube or beam (gas pressure) & not reported & none at full pressure: it behaves nearly as a rigid body, and one-way coupling may suffice & wind as the governing load & R1.1, R4.2, R5.2 \\
Partially inflated, creased, deploying or unpressurized membrane or boom (a few pascals of inflation; creases cut the modulus up to 100-fold) & not quantified & wind of 5--9 Pa of the order of the stiffness; large deformation, where solvers are least reliable & --- & R4.2, R5.2 \\
\rowcolor{tablestripe}Slender mast or lattice (bending) & 120 (remote-sensing mast), about 46 (3 m aluminum tube): outside & bending fatigue, margin of about 5, with a structural \(Q\) of 100--250 & rarefaction (\(\mathrm{Kn}\approx4\times10^{-4}\) for 25 mm tubes); aeroelastic model of the flown mast & 2.2, 2.3 \\
Rigid solar panel (bending) & 75 (MER): 13 times outside & thinning moves it into the class (\(Mf_n\propto t^2\)) and its edge-on aerodynamics into the transitional regime & aeroelastic model of the flown panels & 2.2, 2.3 \\
\rowcolor{tablestripe}Fan-fold or roll-out solar array: Phoenix, InSight, ROSA type (bending of ribs and booms) & 1.6--2.5 (UltraFlex), 0.51 (roll-out): inside & flapping mode (about 1.4 Hz on Phoenix); resonant response; dust collecting in the folds & --- & R5.3, 2.2, 2.3 \\
Tensioned membrane: flat panel, roof, dome, hypar, sunshade (mounting tension, exceeded at mean wind by the wind-induced tension) & 0.65 (reference membrane): 8.8 times inside & resonant response (\(Q=14.6\)); fretting at hinges and pointing loss; dust detuning; thin-edge \(\mathrm{Kn}\) of 0.15--0.39; aerodynamic damping of curved geometries & tension fatigue (margin \(10^3\)--\(10^4\)); flutter (\(\mu_m=0.28\)); triboelectric load (0.23\% of \(q\)); lock-in, removed by a tension of 250 N/m or more & R5.1, R5.2, 2.1--2.3 \\
\rowcolor{tablestripe}Gossamer film or blanket (tension) & 0.63 (0.3 kg/m² blanket): inside & dust as the dominant modal mass (a 50 μm deposit multiplies the wet mass of a 12.5 μm film 3.4-fold); film \(\mathrm{Kn}\) of 0.3--0.5 & --- & R3.2, 2.2, 2.3 \\
Sensing element, fiber or wind tell (fiber elasticity and gravity) & not applicable & transitional \(\mathrm{Kn}\) (about 1 for a 10 μm fiber); a 3 Hz resonance that amplifies wind fluctuations 6.5-fold (Phoenix Telltale) & --- & R3.2, R5.3 \\
\bottomrule
\end{longtable}

\begin{longtable}[]{@{}
  >{\raggedright\arraybackslash}p{(\columnwidth - 10\tabcolsep) * \real{0.11}}
  >{\raggedright\arraybackslash}p{(\columnwidth - 10\tabcolsep) * \real{0.14}}
  >{\raggedright\arraybackslash}p{(\columnwidth - 10\tabcolsep) * \real{0.19}}
  >{\raggedright\arraybackslash}p{(\columnwidth - 10\tabcolsep) * \real{0.19}}
  >{\raggedright\arraybackslash}p{(\columnwidth - 10\tabcolsep) * \real{0.21}}
  >{\raggedright\arraybackslash}p{(\columnwidth - 10\tabcolsep) * \real{0.16}}@{}}
\caption{Response regimes ordered by reduced velocity \(U/(f_nL_c)\), with the parameters that govern each and their values on Earth and on Mars for the reference membrane of Section 2.1 (\(L_c=1\) m, \(T=10\) N/m, \(U_c=10\) m/s unless stated). Section numbers prefixed with R refer to the companion review \citep{companion_review}.\label{tbl:regimes}}\tabularnewline
\toprule
Regime & \(U/(f_nL_c)\) & What happens & Governing parameters & Earth vs Mars & Status (sections) \\
\midrule
\endfirsthead
\toprule
Regime & \(U/(f_nL_c)\) & What happens & Governing parameters & Earth vs Mars & Status (sections) \\
\midrule
\endhead
Gust transient of a stiff structure & below 1 (0.12 for a 6 m hypar at 14.25 Hz) & the structure responds faster than the gust crosses it; two-way coupling is needed for the transient, static analysis suffices for the mean & gust amplitude and rise, \(f_n\) & terrestrial air only & method transfers; no Martian case (R5.2) \\
\rowcolor{tablestripe}Lock-in (vortex-induced resonance) & about \(1/\mathrm{St}=5\) for \(\mathrm{St}=0.2\); 0.8--1.95 measured on membranes & shedding locks onto a mode and the damping collapses; a membrane self-limits by geometric stiffening & \(\mathrm{St}\), reduced velocity of lock-in, \(\zeta_{tot}\); the lock-in width depends on \(M_R\) & lock-in speed 11.9 vs 38.4 m/s; self-limited amplitude 6.50 vs 2.77 mm (ratio 0.43); with mean-wind stiffening not reached on Mars, unless lock-in occurs near 1.95 (then near 38 m/s) & open: the reduced velocity of lock-in is a coefficient of the geometry, and the width needs flow at Martian density (R5.1, 2.1, 2.3) \\
Resonant (unsteady) response & 1--10 (1.3 at 10 m/s, about 5 at the lock-in speed) & narrow-band part of the buffeting response; unsteady aerodynamic derivatives replace the quasi-steady ones and may change sign & \(\zeta_a\propto\rho_fU/\sqrt M\), \(\zeta_s=\tan\delta/2\), \(Q=1/(2\zeta_{tot})\); added mass \(m_a=\Gamma\rho_fL_c\); mass ratio \(\mu^*=\sigma/(\rho_fL_c)\) & \(\zeta_a\) 0.544 vs 0.0294; \(Q\) 0.91 vs 14.6; \(m_a\) 11.5 vs 0.19 times the dry mass; \(\mu^*\) about 0.06 vs 3.6; air density cancels from the resonant amplitude, linear ratio 0.27 & open: aerodynamic damping at these reduced velocities (2.1, 2.3) \\
\rowcolor{tablestripe}Quasi-static buffeting & well above 10 (of order 200 at the turbulence spectral peak, 0.075 Hz) & the structure follows the gusts; 96--98\% of the response variance; about \(10^5\) cycles per sol on Mars & \(q\), \(C_D\), \(I_u\), admittance, gust response factor & load 60 times lower on Mars; buffeting amplitude 0.9--2.0 mm for \(I_u\) of 0.15--0.30 at the Martian mean-wind operating point & quasi-steady theory transfers; \(I_u\) in the resonant band to be measured (R5.2, 2.3, 3.1) \\
Galloping & above an onset speed set by mass and structural damping & self-excited by negative aerodynamic damping; no coincidence of frequencies needed & \(a_1=dC_L/d\alpha+C_D\); onset \(U_{gallop}\propto M\zeta_s\omega_n/\rho_f\) & onset about 60 times higher on Mars (\(\propto1/\rho_f\), no cancellation) & screen: the sign of \(a_1\) is unknown at thin edges (2.3) \\
\rowcolor{tablestripe}Flutter & set by the mass parameter rather than by a reduced-velocity window & coupled-mode stability & \(\mu_m=\rho_fL_c/\sigma=1/\mu^*\) & \(\mu_m\) 16.9 vs 0.28 (0.137 with dust) & closed by margin (2.3) \\
\bottomrule
\end{longtable}

\hypertarget{similarity-and-dimensional-analysis-for-martian-wind-engineering}{%
\section{Similarity and Dimensional Analysis for Martian Wind Engineering}\label{similarity-and-dimensional-analysis-for-martian-wind-engineering}}

\hypertarget{governing-parameters-and-dimensionless-groups}{%
\subsection{Governing Parameters and Dimensionless Groups}\label{governing-parameters-and-dimensionless-groups}}

This section and the two that follow answer the question posed in Section 1 by dimensional analysis. The analysis is not carried out to produce numbers. It is carried out to decide where effort should go. Each dimensionless group states how a mechanism extrapolates from Earth to Mars, and that information is enough to sort every open question into a small number of categories, from ``closed by arithmetic'' to ``requires new physics''. Section 2.1 sets up the groups and derives the central result; Section 2.2 places the Martian atmosphere, the structures at risk and the terrestrial facilities on the resulting similarity map; Section 2.3 establishes what actually fails, turns the map into a triage of experimental and computational effort, and states the question that the analysis can pose but not close.

\hypertarget{scope-and-governing-equations}{%
\subsubsection{Scope and governing equations}\label{scope-and-governing-equations}}

We consider a light flexible structure standing in wind on the Martian surface: a tensioned membrane, a gossamer blanket, a roll-out solar wing, a thinned panel. The flow is incompressible and slow. For surface winds up to 30 m/s the Mach number stays below about 0.13, and the associated density variation, of order \(\mathrm{M}^2/2\), is about 1\%; compressibility is therefore not relevant to wind engineering at the surface. It matters for rotors, flight and entry, which lie outside the scope of this article, and \(\mathrm{M}\) is excluded here as a decision of scope, not as an oversight.

The fluid obeys Navier--Stokes equations, here written in their incompressible form:

\[\nabla\cdot\mathbf u=0,\qquad \rho_f\left(\frac{\partial\mathbf u}{\partial t}+(\mathbf u\cdot\nabla)\mathbf u\right)=-\nabla p+\mu\nabla^2\mathbf u+\rho_f\mathbf g .\]

The structure is a Kelvin--Voigt solid, whose viscous term is the simplest internal dissipation that introduces no new variable,

\[\rho_s\frac{\partial^2\mathbf d}{\partial t^2}=\nabla\cdot\boldsymbol\sigma_s+\rho_s\mathbf g,\qquad \boldsymbol\sigma_s=\mathcal C:\boldsymbol\varepsilon(\mathbf d)+\eta_s\,\mathcal C:\frac{\partial\boldsymbol\varepsilon(\mathbf d)}{\partial t},\]

with \(\mathbf d\) the structural displacement and \(\eta_s\) a retardation time in seconds. At the interface the fluid velocity equals the structural velocity (no slip) and the tractions balance. Poisson's ratio \(\nu\) is dimensionless by definition and is therefore itself one of the governing groups, even though it combines with nothing from the fluid: it controls the shape of the elastic response, not its magnitude.

\hypertarget{two-time-scales-and-where-the-strouhal-number-comes-from}{%
\subsubsection{Two time scales, and where the Strouhal number comes from}\label{two-time-scales-and-where-the-strouhal-number-comes-from}}

Lengths are scaled with \(L_c\), velocities with \(U_c\) and pressure with \(\rho_fU_c^2\). The natural choice for time is the convective scale \(L_c/U_c\), which produces the Reynolds number \(\mathrm{Re}=\rho_fU_cL_c/\mu\) and the Froude number \(\mathrm{Fr}=U_c/\sqrt{gL_c}\). That choice has a hidden consequence: it silently fixes \(\mathrm{St}\equiv1\) and removes from the formulation all information about the natural frequency of the structure relative to the residence time of the flow. Scaling time instead with a physical structural period \(1/f\), for instance that of the first mode, gives the unsteady term a coefficient,

\[\underbrace{\left(\frac{fL_c}{U_c}\right)}_{\mathrm{St}}\frac{\partial\mathbf u^*}{\partial\tau}+(\mathbf u^*\cdot\nabla^*)\mathbf u^*=-\nabla^*p^*+\frac{1}{\mathrm{Re}}\nabla^{*2}\mathbf u^*+\frac{1}{\mathrm{Fr}^2}\hat{\mathbf g},\]

so that \(\mathrm{St}=fL_c/U_c\) appears. It is the parameter that governs lock-in and flutter, and it vanishes from any framework built on a single time scale.

A caution follows. Built with the same frequency, the Strouhal number and the reduced velocity \(U_c/(fL_c)\) are exact reciprocals, and counting them as two independent similarity conditions is an error. The physical content is different, however. The familiar ``\(\mathrm{St}\approx0.2\) for a bluff body'' refers to the shedding frequency, which the flow sets, whereas the reduced velocity of a structure is built with its natural frequency, which the structure sets. When the two frequencies differ they are independent quantities, and the statement that they coincide is precisely the lock-in condition. The reciprocity is an identity; lock-in is a physical hypothesis. Much of what follows depends on keeping that distinction in view.

\hypertarget{the-groups-and-three-points-of-notation}{%
\subsubsection{The groups, and three points of notation}\label{the-groups-and-three-points-of-notation}}

Carried through the fluid, the structure and the interface, the non-dimensionalization yields the groups of Table~\ref{tbl:groups}.

\begin{longtable}[]{@{}
  >{\raggedright\arraybackslash}p{(\columnwidth - 4\tabcolsep) * \real{0.29}}
  >{\raggedright\arraybackslash}p{(\columnwidth - 4\tabcolsep) * \real{0.13}}
  >{\raggedright\arraybackslash}p{(\columnwidth - 4\tabcolsep) * \real{0.58}}@{}}
\caption{Dimensionless groups of the coupled problem and what each governs.\label{tbl:groups}}\tabularnewline
\toprule
Group & Definition & What it governs \\
\midrule
\endfirsthead
\toprule
Group & Definition & What it governs \\
\midrule
\endhead
Reynolds & \(\mathrm{Re}=\rho_fU_cL_c/\mu\) & internal split between inertia and viscosity \\
\rowcolor{tablestripe}Froude & \(\mathrm{Fr}=U_c/\sqrt{gL_c}\) & internal split between inertia and gravity \\
Structural Cauchy & \(\mathrm{Ca}_s=\rho_sU_c^2/E=(U_c/c_s)^2\) & deformability of the structure \\
\rowcolor{tablestripe}Structural Deborah & \(\mathrm{De}_s=\eta_sU_c/L_c\) & internal dissipation of the material \\
Density ratio & \(M_R=\rho_f/\rho_s\) & fluid--structure coupling \\
\rowcolor{tablestripe}Strouhal & \(\mathrm{St}=fL_c/U_c\) & cadence of shedding \\
Knudsen & \(\mathrm{Kn}=\lambda/L_{ref}\) & validity of the continuum \\
\rowcolor{tablestripe}Flutter mass parameter & \(\mu_m=\rho_fL_c/\sigma\) & propensity to flutter \\
\bottomrule
\end{longtable}

Three points of notation prevent confusion later.

First, the Cauchy number is built here with the density of the solid. \(\mathrm{Ca}_s\) compares the inertia of the structure with its own stiffness, and because \(c_s=\sqrt{E/\rho_s}\) is the elastic wave speed it is the structural analog of the Mach number: it compares the flow speed with the speed at which the solid redistributes a disturbance internally. The membrane and inflatable literature \citep[Secs. 4.2, 5]{companion_review} uses the density of the fluid instead, and that group is the aerodynamic Cauchy number \(\mathrm{Ca}_f=\rho_fU_c^2/E=M_R\,\mathrm{Ca}_s\). Both are legitimate, but they measure different things, and the distinction is not decorative. Non-dimensionalizing the fluid stress at the interface gives

\[\frac{\boldsymbol\sigma_f}{E}\sim \mathrm{Ca}_f\left[(\mathbf u^*\cdot\nabla^*)\mathbf u^*+\frac{1}{\mathrm{Re}}\nabla^{*2}\mathbf u^*+\frac{1}{\mathrm{Fr}^2}\hat{\mathbf g}\right],\]

in which the bracket is of order one. \(\mathrm{Ca}_f\) sets the magnitude of the fluid stress on the structure, whereas \(\mathrm{Re}\) and \(\mathrm{Fr}\) govern only how that stress is distributed internally. With \(\rho_f\) in place of \(\rho_s\) in the structural group this factorization would not close.

Second, for a sheet of areal mass \(\sigma=\rho_st\) (with \(t\) the thickness), the mass ratio \(\mu^*=\sigma/(\rho_fL_c)\) used in that literature is the reciprocal of the flutter mass parameter, and \(\mu_m=M_R\,L_c/t\). \(M_R\), \(\mu_m\) and \(\mu^*\) are therefore one quantity at increasing geometric specification, not three groups.

Third, the internal damping group \(\mathrm{De}_s\) contains no property of the fluid, so it cannot differ between planets. Its value hides an assumption that matters later. In a Kelvin--Voigt solid the complex modulus is \(E(1+i\omega\eta_s)\) and the loss factor is \(\tan\delta=\omega\eta_s\); the value \(\eta_s=1.43\times10^{-4}\) s used below gives \(\tan\delta\approx0.009\) at 10 Hz, consistent with the \(\tan\delta=0.01\) of the reference membrane. But Kelvin--Voigt dissipation is viscous (\(\tan\delta\propto\omega\)), whereas the structural damping \(\zeta_s=\tan\delta/2\) used from here on assumes hysteretic loss, independent of frequency. They are not the same material. Across the design space the natural frequency spans 2.4--38 Hz, a factor of 16, so the uncertainty in \(\tan\delta\) is one of mechanism as well as of value. Sections 2.2 and 2.3 show that this single coefficient ends up governing the whole problem.

\hypertarget{the-groups-evaluated-on-both-planets}{%
\subsubsection{The groups evaluated on both planets}\label{the-groups-evaluated-on-both-planets}}

To isolate the effect of the atmosphere, the groups are evaluated at the same \(L_c=1\) m and \(U_c=10\) m/s on both planets. For \(\mathrm{Ca}_s\) and \(\mathrm{De}_s\) a generic aluminum structure is taken, with an effective density of 1000 kg/m³ (an effective structural mass, not the density of the metal), \(E=70\) GPa and \(\eta_s=1.43\times10^{-4}\) s. Martian air is taken at \(\rho_f=0.020\) kg/m³ and \(\mu=1.06\times10^{-5}\) Pa s (Sutherland's law for CO\(_2\) at 210 K), the dense end of a band discussed in Section 2.2; terrestrial air at \(\rho_f=1.2\) kg/m³ and \(\mu=1.8\times10^{-5}\) Pa s. Table~\ref{tbl:groups-planets} gives the result.

\begin{longtable}[]{@{}llll@{}}
\caption{Dimensionless groups evaluated on Earth and on Mars at \(L_c=1\) m and \(U_c=10\) m/s (\(\mathrm{Ca}_s\) and \(\mathrm{De}_s\) for a generic aluminum structure).\label{tbl:groups-planets}}\tabularnewline
\toprule
Group & Earth & Mars & Mars/Earth \\
\midrule
\endfirsthead
\toprule
Group & Earth & Mars & Mars/Earth \\
\midrule
\endhead
\(\mathrm{Re}\) & \(6.67\times10^5\) & \(1.89\times10^4\) & 1/35.3 \\
\rowcolor{tablestripe}\(\mathrm{Fr}\) & 3.19 & 5.19 & 1.63 \\
\(\mathrm{Ca}_s\) & \(1.43\times10^{-6}\) & \(1.43\times10^{-6}\) & \textbf{1} \\
\rowcolor{tablestripe}\(\mathrm{De}_s\) & \(1.43\times10^{-3}\) & \(1.43\times10^{-3}\) & \textbf{1} \\
\(M_R\) & \(1.2\times10^{-3}\) & \(2.0\times10^{-5}\) & 1/60 \\
\rowcolor{tablestripe}\(\mathrm{Ca}_f=M_R\,\mathrm{Ca}_s\) & \(1.71\times10^{-9}\) & \(2.86\times10^{-11}\) & 1/60 \\
\(\mathrm{Kn}\) at \(L=1\) m & \(6.8\times10^{-8}\) & \(1.0\times10^{-5}\) & continuum on both \\
\rowcolor{tablestripe}\(\mathrm{Kn}\) at \(L=100\) μm & \(6.8\times10^{-4}\) & 0.10 & transitional on Mars \\
\bottomrule
\end{longtable}

Three readings of Table~\ref{tbl:groups-planets} govern everything that follows.

\textbf{The structural groups do not change.} \(\mathrm{Ca}_s\) and \(\mathrm{De}_s\) are identical on both planets because they contain no property of the fluid. What distinguishes Mars from Earth is therefore not the stiffness or the internal damping of the structure; it is exclusively the fluid around it, acting through \(M_R\) (and with it \(\mathrm{Ca}_f\)) and through \(\mathrm{Kn}\). The operational corollary is strong: anything that depends only on \(\mathrm{Ca}_s\), \(\mathrm{De}_s\) or \(\nu\) can be characterized on Earth and transfers to Mars exactly.

\textbf{The Reynolds number falls by a factor of 35.} The lower viscosity of cold CO\(_2\) offsets part of the density drop, so estimating the change from density alone overstates it by a factor of about 1.7. Even so, \(\mathrm{Re}\approx1.9\times10^4\) remains far above the \(10^2\)--\(10^3\) at which periodic vortex shedding sets in on bluff bodies: the periodic excitation does not disappear on Mars, it carries less energy, energy that is then amplified far more. This persistence of shedding is a load-bearing premise, which licenses \(\mathrm{St}=0.2\), the lock-in condition and the failure analysis of Section 2.3. Its domain is the body, where \(\mathrm{Kn}\sim10^{-5}\); at a thin edge, where \(\mathrm{Kn}\) reaches 0.15--0.39, rarefaction may disorganize the shedding (Section 2.2).

\textbf{The Knudsen number is the only group that changes regime.} For a 1 m body the continuum premise holds on both planets; at the 100 μm scale of a thin edge it holds on Earth and not on Mars.

The comparison at a common \(U_c\) and \(L_c\) isolates the atmosphere, but it is not how a rotor is designed: producing the same force at one sixtieth of the density requires \(\sqrt{60}\approx7.7\) times the speed, which is why the blades of Ingenuity turn much faster than an equivalent terrestrial rotor. For wind-loaded surface structures, however, the speed is imposed by the atmosphere, not chosen, and the common-speed comparison is the relevant one.

\hypertarget{the-reference-membrane-added-mass-damping-and-quality-factor}{%
\subsubsection{The reference membrane: added mass, damping and quality factor}\label{the-reference-membrane-added-mass-damping-and-quality-factor}}

The groups alone do not say how a structure responds. For that, a reference case is needed: a square membrane of polyimide with a thin glass-fiber ply, \(\rho_s=1420\) kg/m³, \(E=2.5\) GPa, equivalent thickness \(t=50\) μm, dry areal mass \(\sigma=0.0710\) kg/m², side \(L_c=1\) m and mounting tension \(T=10\) N/m. Its drag coefficient is \(C_D=1.2\), its fluctuating-force coefficient \(C_F'\approx0.5\), its loss factor \(\tan\delta=0.01\) (so \(\zeta_s=0.005\)), its added-mass factor \(\Gamma=0.68\) per wetted face for the (1,1) mode, its Strouhal number \(\mathrm{St}=0.2\) and its ultimate strength 231 MPa.

The modal stiffness of the (1,1) mode comes from tension, not from bending: \(k=2\pi^2T/L_c^2=197.4\) N/m³. It depends only on \(T\) and \(L_c\), not on \(\rho_f\) and not on \(\sigma\), and that independence is the key piece of everything that follows. The dry natural frequency is 8.39 Hz.

The added mass, \(m_a=\Gamma\rho_fL_c\), is where the two atmospheres first part ways. On Earth it is 0.816 kg/m², \textbf{11.5 times the dry mass of the membrane}; on Mars it is 0.0136 kg/m², 0.19 times. The wet areal mass \(M=\sigma+m_a\) is 0.887 kg/m² on Earth and 0.0846 kg/m² on Mars, and the wet natural frequency is 2.37 Hz on Earth against 7.69 Hz on Mars. On Earth the entrained air is not a second-order correction but the dominant term of the modal mass. Two consequences follow. Any areal mass quoted without saying whether it is dry or wet is irreproducible, since the two conventions differ by a factor of 12 on Earth; this section uses wet mass throughout. And a modal test in terrestrial air does not measure the Martian structure, not even approximately: it measures the air.

Damping follows from linearizing quasi-steady drag, which gives an aerodynamic damping coefficient \(c=\rho_fC_DU_c\) per unit area and

\[\zeta_a=\frac{\rho_fC_DU_c}{2\sqrt{kM}}\ \propto\ \frac{\rho_fU_c}{\sqrt M},\qquad \zeta_s=\frac{\tan\delta}{2}=0.005 .\]

The structural damping is invariant to the added mass and takes the same value on both planets. Table~\ref{tbl:damping} gives both, with the quality factor and the lock-in speed, at \(U_c=10\) m/s.

\begin{longtable}[]{@{}llll@{}}
\caption{Damping, quality factor and lock-in speed of the reference membrane on Earth and on Mars at \(U_c=10\) m/s.\label{tbl:damping}}\tabularnewline
\toprule
& Earth & Mars & Mars/Earth \\
\midrule
\endfirsthead
\toprule
& Earth & Mars & Mars/Earth \\
\midrule
\endhead
aerodynamic damping \(\zeta_a\) & 0.544 & 0.0294 & 1/18.5 \\
\rowcolor{tablestripe}structural damping \(\zeta_s\) & 0.005 & 0.005 & 1 \\
total damping \(\zeta_{tot}\) & 0.549 & 0.0344 & 1/16.0 \\
\rowcolor{tablestripe}\(\zeta_a/\zeta_s\) & 109 & 5.9 & --- \\
quality factor \(Q=1/(2\zeta_{tot})\) & 0.91 & 14.6 & 16.0 \\
\rowcolor{tablestripe}lock-in speed \(U=f_nL_c/\mathrm{St}\) & 11.9 m/s & 38.4 m/s & --- \\
\bottomrule
\end{longtable}

On Earth the air practically overdamps the membrane. On Mars the aerodynamic damping falls about 18-fold but does not drop below the structural one: it remains about six times larger. Martian air still damps more than the material does; both are simply small. \textbf{Mars places the structure in a resonant regime where Earth places the same object in an overdamped one.} The only exception is near-calm air: the crossover \(\zeta_a=\zeta_s\) occurs at about 1.7 m/s on Mars (0.09 m/s on Earth), below which damping is structural. For any wind condition that loads the structure, aerodynamic damping dominates on both planets, and at 38 m/s the Martian ratio \(\zeta_a/\zeta_s\) rises to 22.6, so the approximation \(\zeta_{tot}\approx\zeta_a\) becomes more valid, not less, exactly where it is used. The factor of 16 is not an artifact of the chosen condition either: the ratio of total damping between the planets stays between 14 and 18 across the whole wind envelope of 5--44 m/s (the upper end is a design envelope derived from dust-devil migration speeds \citep{bickel_dust_2025}), and between 9 and 18 when the tension varies by a factor of 500 (1--500 N/m).

One premise of Table~\ref{tbl:damping} has to stay in view, because everything below inherits it. The aerodynamic damping used here is the quasi-steady linearization of the drag of a plate facing the wind, which is exact only when the flow readjusts within a cycle of the motion, at reduced velocities \(U/(f_nL_c)\) well above 10; at the natural frequency of the reference membrane the reduced velocity is 1.3 at 10 m/s and about 5 at the lock-in speed. The expression therefore gives the right scale and the right dependence on \(\rho_f\), \(U\) and \(M\), but it is an estimate for one geometry, not a measured coefficient. Section 2.3 returns to it as the main open question of the analysis.

\hypertarget{the-central-result-air-density-cancels-from-the-resonant-response}{%
\subsubsection{The central result: air density cancels from the resonant response}\label{the-central-result-air-density-cancels-from-the-resonant-response}}

The linear resonant amplitude is the forcing divided by the damping at the natural frequency, \(X_{res}=F_0/(2k\zeta_{tot})=F_0/(c\,\omega_n)\). With a fluctuating pressure \(F_0=\tfrac12\rho_fC_F'U_c^2\) and, in the aerodynamically damped regime, \(c=\rho_fC_DU_c\),

\[X_{res}=\frac{\tfrac12\rho_fC_F'U_c^2}{\rho_fC_DU_c\,\omega_n}=\frac{C_F'}{2C_D}\,\frac{U_c}{\omega_n}.\]

The explicit air density cancels. The forcing scales with \(\rho_fU_c^2\), the aerodynamic damping with \(\rho_fU_c\), and the stiffness supplied by the tension does not depend on the planet. What remains of the atmosphere acts only indirectly, through the added mass that sets \(\omega_n\) and through the structural damping \(\zeta_s\), which does not scale with \(\rho_f\). If lock-in is imposed in addition, \(\omega_n=2\pi \mathrm{St}\,U_c/L_c\), the wind speed cancels as well:

\[\frac{X_{res}}{L_c}=\frac{C_F'}{4\pi\,\mathrm{St}\,C_D}=0.166 .\]

This is a universal constant, free of \(\rho_f\), \(U_c\), \(M\) and \(k\). It is the well-known self-limiting character of vortex-induced vibration, and it confirms that the cancellation is the structure of the problem, not an artifact of the parametrization. The cancellation needs only that the aerodynamic damping scale as \(\rho_fU_c\), whatever its coefficient. Unsteady aerodynamic damping at a given reduced velocity scales that way too, with a coefficient that depends on the geometry and the Reynolds number, so the result survives a better damping model as a statement of scaling. What does not survive automatically is any number obtained with \(C_D\) standing in for that coefficient, including the quality factors above.

How much smaller, then, is the Martian response? Three figures answer the question, each under its own condition, and they must be kept apart because each compares something different.

\begin{itemize}
\tightlist
\item
  \textbf{Linear response at a common wind speed} (\(U_c=10\) m/s on both planets). The load falls 60-fold and the dynamic amplification \(Q\) rises 16-fold, so the linear resonant amplitude falls by a factor of only about 4: the Mars-to-Earth ratio is \((1/60)\times16=0.27\). With aerodynamic damping alone the ratio would be \(\omega_{n,\oplus}/\omega_{n,M}=2.37/7.69=0.31\); the structural damping, common to both planets, brings it to 0.27. This is the residue of the atmosphere acting through the added mass and \(\zeta_s\).
\item
  \textbf{Self-limited response, each planet at its own lock-in speed} (11.9 m/s on Earth, 38.4 m/s on Mars). The linear model overstates the absolute amplitude by a factor of about 60 (16.6 cm against 2.77 mm), because a real membrane cannot deflect without stretching: it stiffens geometrically and detunes itself (Section 2.3). In that self-limited regime the amplitude scales as \(\sqrt{\zeta_{tot}}\) rather than \(1/\zeta_{tot}\), and the amplitudes are 6.50 mm on Earth and 2.77 mm on Mars, a ratio of 0.43 (a factor 2.3, not 4). The direction does not change and the argument is strengthened: the real reduction is even smaller than the one that already contradicted intuition. Because the lock-in speed differs between planets, this ratio is a like-for-like comparison and an upper bound, not an operating point.
\item
  \textbf{Buffeting at mean wind for the reference membrane.} Once mean-wind stiffening is included, the reference membrane does not reach lock-in at all, and its fluctuating response is buffeting, 0.9--2.0 mm (below). This is the operating point.
\end{itemize}

The headline, with both of its numbers, is this: \textbf{the static load falls 60-fold, the dynamic amplification rises 16-fold, and the resonant amplitude falls only about 4-fold in the linear estimate and 2.3-fold in the self-limited regime. The intuition that a weakly coupled structure has a small problem fails by a factor of 15 to 25.} The companion review notes that the mass ratio \(\mu^*\) is about 60 times higher on Mars, ``which may weaken coupling'' \citep[Sec. 4.2]{companion_review}; it does, but in the forcing, not in the response.

No classical dimensionless group captures this result. Neither \(\mathrm{Re}\), nor \(\mathrm{Fr}\), nor \(\mathrm{Ca}_s\), nor \(M_R\), nor the product \(\mathrm{Ca}_f\) reveals it on its own; it requires the ratio of forcing to damping, that is, the quality factor \(Q\), which has to be constructed on purpose. \(\mathrm{Ca}_f\) governs the forcing, not the response, and is therefore not an indicator of dynamic severity. This is the reason why classical similarity analysis, by itself, is not enough to decide where to spend effort, and it is why Section 2.3 adds a response-based triage to the group-based one.

\hypertarget{the-real-operating-point-under-mean-wind}{%
\subsubsection{The real operating point under mean wind}\label{the-real-operating-point-under-mean-wind}}

Everything above is evaluated at the mounting tension. A membrane, however, cannot move out of plane without lengthening. For a deflected shape \(w(x)=x_0\sin(\pi x/L_c)\) the von Kármán arc strain is \(\varepsilon=(\pi^2/4)(x_0/L_c)^2\), and it costs tension, \(\Delta T=Et\varepsilon\). Static equilibrium under the net mean pressure \(p=\tfrac12\rho_fU^2C_D\) then reads

\[\frac{2\pi^2\left[T+Et\,\tfrac{\pi^2}{4}(x_0/L_c)^2\right]}{L_c^2}\,x_0=p .\]

Solving it for the reference membrane at \(T=10\) N/m gives the values of Table~\ref{tbl:mean-wind}.

\begin{longtable}[]{@{}llllll@{}}
\caption{Mean-wind operating point of the reference membrane on Mars at \(T=10\) N/m: deflection, wind-induced tension and stiffened natural frequency.\label{tbl:mean-wind}}\tabularnewline
\toprule
\(U\) (m/s) & \(p\) (Pa) & mean deflection & wind-induced \(\Delta T\) & \(T_{ef}/T\) & effective \(f_n\) \\
\midrule
\endfirsthead
\toprule
\(U\) (m/s) & \(p\) (Pa) & mean deflection & wind-induced \(\Delta T\) & \(T_{ef}/T\) & effective \(f_n\) \\
\midrule
\endhead
11 & 1.45 & 4.5 mm & 6.3 N/m & 1.63 & 9.8 Hz (+28\%) \\
\rowcolor{tablestripe}15 & 2.70 & 6.2 mm & 12.0 N/m & 2.20 & 11.4 Hz (+48\%) \\
44 & 23.2 & 14.9 mm & 68.8 N/m & 7.88 & 21.6 Hz (+181\%) \\
\bottomrule
\end{longtable}

Four consequences follow, none of which appeared in the earlier treatments on which this analysis builds.

\begin{enumerate}
\def\labelenumi{\arabic{enumi}.}
\tightlist
\item
  \textbf{At mean wind, the tension induced by the wind exceeds the mounting tension} (12 against 10 N/m at 15 m/s). The reference case does not describe a pre-tensioned state; it describes a state in which the load sets the tension.
\item
  \textbf{The natural frequency shifts by +48\% at mean wind.} For comparison, the dust layer of Section 2.3 shifts it by −7.8\%, which already exceeds the half-power bandwidth (7.5--11.6\%) and is a first-order detuning. The mean-wind shift is six times larger.
\item
  \textbf{Lock-in at 38.4 m/s is not reachable.} Solving the lock-in condition self-consistently, \(f_n(T_{ef}(U))=\mathrm{St}\,U/L_c\), moves the crossing to about 600 m/s: the membrane stiffens with the wind faster than the wind raises the shedding frequency. At \(T=10\) N/m there is no lock-in on Mars for the shedding Strouhal number of 0.2 assumed here; Section 2.3 shows that this verdict depends on the reduced velocity at which the real geometry locks in. The fluctuating response is instead buffeting at the nonlinear operating point. With the tangent stiffness at \(T_{ef}=22\) N/m and a pressure fluctuation \(2I_uqC_D\), the fluctuating amplitude is 0.91, 1.24 and 1.96 mm (edge slopes of 0.16°, 0.22° and 0.35°) for turbulence intensities \(I_u\) of 0.15, 0.20 and 0.30, between 1.4 and 3.0 times smaller than the 2.77 mm of the lock-in route. The amplitude now depends on \(I_u\), a measurable atmospheric quantity, rather than on a lock-in condition that does not occur.
\item
  \textbf{The mean stress induced by the wind (239 kPa at 15 m/s) is about five times the alternating stress} of the lock-in route (47 kPa). It remains about 0.1\% of the ultimate strength, so the fatigue conclusion of Section 2.3 stands, now closed in terms of mean stress as well as amplitude.
\end{enumerate}

The lock-in risk therefore lives in the tension, and it is bounded on both sides. At low tension, mean-wind stiffening removes it; at high tension the natural frequency itself removes it (\(T=250\) N/m puts lock-in at 192 m/s). The window of tension in which lock-in is a real risk is narrower than it first appears. Tensioning, however, does not damp: raising the tension raises \(Q\) from 14.6 to 36--46, and all it does is move the lock-in speed out of the wind envelope. This is the cheapest design lever of the problem, and it reappears in Section 2.3.

One caveat is stated honestly. The calculation applies modal von Kármán stiffening to a static problem, and a bulged membrane does not take the shape of the (1,1) mode; an exact square-membrane solution differs by about 50\%. An error of a factor of 2 changes none of the four consequences (the self-consistent lock-in crossing would still lie at several hundred meters per second, and \(\Delta T/T\) would still be of order one at mean wind), but any figure intended for design requires a geometrically nonlinear model. The density cancellation is a scaling statement about the structure of the problem, valid on every branch; the absolute amplitudes are not supplied by it.

\hypertarget{similarity-ranges-mars-versus-terrestrial-facilities}{%
\subsection{Similarity Ranges: Mars versus Terrestrial Facilities}\label{similarity-ranges-mars-versus-terrestrial-facilities}}

Section 2.1 established two things: the whole difference between Mars and Earth lies in the fluid, and that difference does not make the dynamic response of a light structure small. This subsection places three things on the same similarity axes. The first is the range that Mars itself spans, which is a band rather than a point. The second is the set of structures that fall inside the problem at all, which turns out to be a well-defined class: membranes and other light, flexible structures, and, among the hardware flown so far, only the fan-fold solar arrays of Phoenix and InSight. The third is what terrestrial facilities can reproduce of that range.

\hypertarget{mars-is-a-band-not-a-point}{%
\subsubsection{Mars is a band, not a point}\label{mars-is-a-band-not-a-point}}

The two Martian values most often quoted together, \(\rho_f=0.020\) kg/m³ and a mean free path of 10 μm, do not describe the same thermodynamic state. With the gas constant of CO\(_2\), \(R=188.9\) J/(kg K), at 210 K and with \(\lambda=k_BT_g/(\sqrt2\pi d^2p)\) for a collision diameter \(d=3.3\times10^{-10}\) m, the consistent states are those of Table~\ref{tbl:thermo}.

\begin{longtable}[]{@{}llllll@{}}
\caption{Thermodynamically consistent states of the Martian surface atmosphere at 210 K, with the class boundary and the edge Knudsen numbers each implies.\label{tbl:thermo}}\tabularnewline
\toprule
Branch & \(p\) & \(\rho_f\) & \(\lambda\) & class boundary & \(\mathrm{Kn}\) at 50 μm / 25 μm \\
\midrule
\endfirsthead
\toprule
Branch & \(p\) & \(\rho_f\) & \(\lambda\) & class boundary & \(\mathrm{Kn}\) at 50 μm / 25 μm \\
\midrule
\endhead
global mean & 610 Pa & 0.0154 kg/m³ & 9.8 μm & 4.41 kg Hz/m² & 0.20 / 0.39 \\
\rowcolor{tablestripe}dense end & 793 Pa & 0.020 kg/m³ & 7.6 μm & 5.73 kg Hz/m² & 0.15 / 0.30 \\
\bottomrule
\end{longtable}

The two effects are anticorrelated. The branch that lowers the class boundary raises the Knudsen numbers, and the other way round, so it is not possible to take the favorable half of each. The analysis therefore works with the band of 610--800 Pa at 210 K and carries the result through, evaluating at the dense end where a single number is needed. On top of this band, the density varies by up to about 25\% seasonally as polar CO\(_2\) sublimates and condenses, and with altitude; surface temperature ranges from about 150 to 300 K, so the viscosity used here is an order-of-magnitude estimate.

\hypertarget{which-structures-belong-to-the-problem}{%
\subsubsection{Which structures belong to the problem}\label{which-structures-belong-to-the-problem}}

The problem described in Section 2.1 exists only if the atmosphere, rather than the material, sets the damping, that is, if \(\zeta_a>\zeta_s\). Writing \(\sqrt{kM}=2\pi f_nM\), this condition becomes an operational criterion:

\[M\,f_n<\frac{\rho_f\,C_D\,U}{4\pi\,\zeta_s}.\]

With Martian values (\(U=15\) m/s, \(C_D=1.2\), \(\tan\delta=0.01\), \(\rho_f=0.020\) kg/m³) a structure belongs to the class if \(Mf_n<5.73\) kg Hz/m², with \(M\) the wet areal mass. The criterion is the product of two quantities that any designer knows about their own structure. All four sensitivities have unit elasticity, since the boundary is exactly proportional to \(\rho_fC_DU/\tan\delta\), so an error factor in any of them is the same factor in the boundary (Table~\ref{tbl:boundary}).

\begin{longtable}[]{@{}ll@{}}
\caption{Sensitivity of the class boundary \(Mf_n\) to wind speed, loss factor and atmospheric state.\label{tbl:boundary}}\tabularnewline
\toprule
Condition & Class boundary (kg Hz/m²) \\
\midrule
\endfirsthead
\toprule
Condition & Class boundary (kg Hz/m²) \\
\midrule
\endhead
\(U=11\) m/s & 4.20 \\
\rowcolor{tablestripe}\(U=15\) m/s (reference) & 5.73 \\
\(U=18\) m/s & 6.88 \\
\rowcolor{tablestripe}\(\tan\delta=0.02\) & 2.87 \\
\(\tan\delta=0.05\) & 1.15 \\
\rowcolor{tablestripe}\(\rho_f\) consistent with 610 Pa & 4.41 \\
declared band (610--800 Pa, \(\tan\delta\) 0.01--0.05) & 0.88--5.73 \\
\bottomrule
\end{longtable}

The band spans a factor of 6.5. Of that, a factor of 5 comes from the loss factor and only 1.3 from the thermodynamic band, so the width of the boundary is dominated by \(\tan\delta\).

A third input has unit elasticity as well, and it is not in the band. In the criterion, \(C_D\) stands for the aerodynamic damping coefficient of the geometry at its quasi-steady value, which is the right coefficient for a plate facing the wind, whose damping comes from the change of drag with the relative velocity. For a membrane that moves normal to a flow running along it, as in a roof, a dome or an inflated hypar, the coefficient is a different one; it depends on the Reynolds number and can be much smaller (Section 2.3). The band therefore carries the uncertainty of the material and of the atmosphere, not that of the aerodynamics, and even on the material side it may be narrow: the non-aerodynamic damping measured on a closed ETFE saddle, 2.9\% \citep{qin_fluidstructure_2026}, corresponds to a loss factor near 0.06, above its upper end. Table~\ref{tbl:hardware} places real hardware against the band.

\begin{longtable}[]{@{}
  >{\raggedright\arraybackslash}p{(\columnwidth - 8\tabcolsep) * \real{0.39}}
  >{\raggedright\arraybackslash}p{(\columnwidth - 8\tabcolsep) * \real{0.11}}
  >{\raggedright\arraybackslash}p{(\columnwidth - 8\tabcolsep) * \real{0.09}}
  >{\raggedright\arraybackslash}p{(\columnwidth - 8\tabcolsep) * \real{0.06}}
  >{\raggedright\arraybackslash}p{(\columnwidth - 8\tabcolsep) * \real{0.35}}@{}}
\caption{Flown hardware and candidate light structures placed against the class boundary (\(Mf_n=5.73\) kg Hz/m² at the reference conditions).\label{tbl:hardware}}\tabularnewline
\toprule
Structure & \(M\) (kg/m²) & \(f_n\) (Hz) & \(Mf_n\) & In the class? \\
\midrule
\endfirsthead
\toprule
Structure & \(M\) (kg/m²) & \(f_n\) (Hz) & \(Mf_n\) & In the class? \\
\midrule
\endhead
remote-sensing mast, Curiosity and Mars 2020 & 15.0 & 8 & 120 & no, 21 times outside \\
\rowcolor{tablestripe}rigid solar panels, MER & 2.51 & 30 & 75 & no, 13 times outside \\
\emph{class boundary} & & & \emph{5.73} & \\
\rowcolor{tablestripe}solar array, Phoenix (UltraFlex wings) & ≈1.8 & 1.4 & ≈2.5 & yes, 2.3 times inside \\
solar array, InSight (UltraFlex wings) & ≈1.8 & 0.9--1.4 & 1.6--2.5 & yes, 2.3--3.5 times inside (extrapolated) \\
\rowcolor{tablestripe}reference membrane (Section 2.1) & 0.085 & 7.7 & 0.65 & yes, 8.8 times inside \\
gossamer blanket, 0.3 kg/m² & 0.31 & 2 & 0.63 & yes \\
\rowcolor{tablestripe}roll-out wing, ROSA type & 1.01 & 0.5 & 0.51 & yes \\
\bottomrule
\end{longtable}

The Phoenix and InSight rows are estimates built on the UltraFlex family. For the first-generation wings of the Mars 2001 lander, of the technology that later flew on Phoenix, Spence et al. \citep{spence_next_2005} give almost 900 W at 103 W/kg for the pair, about 4.4 kg and 1.3 kg/m² per wing. The first mode of a next-generation breadboard measured 0.4--0.7 Hz in air, and their finite-element results (0.61 Hz without gravity off-loading and air, 0.3 Hz for a wing of 6 m diameter), scaled as the inverse of the diameter, an extrapolation that the two model values support but no test confirms, put a wing of 2.1 m near 0.9 Hz. Murdoch et al. \citep{murdoch_evaluating_2016} estimated the Phoenix flapping mode at 1.4 Hz, bracketed between 0.7 and 2.1 Hz, from the motion blur of one image of the panels. The Phoenix areal mass runs from 1.3 to 2.2 kg/m² (the manufacturer's 770 W per wing at 100--112 W/kg over about 3.5 m²), and Table~\ref{tbl:hardware} adopts 1.8, also the value of the InSight panels (6.17 kg over 3.49 m²), whose array mode has never been measured; their range spans the 0.9 Hz of the family and the 1.4 Hz of Phoenix. Even the least favorable combination for Phoenix, 2.2 kg/m² at 2.1 Hz, gives 4.6 kg Hz/m², below the boundary.

\textbf{The two fan-fold solar arrays that have flown to Mars lie inside this class}: Phoenix more than twice inside the boundary, with an edge amplitude of about 3.4 mm recovered from that image \citep{murdoch_evaluating_2016}, and InSight between two and three and a half times inside. Vacuum tests of the Mars 2001 wings had already shown the dependence on the air that defines the class: the higher modes were larger and more pronounced than in air, which the designers hypothesize is air drag \citep{spence_next_2005}. The rigid panels of MER and the remote-sensing mast lie 13 and 21 times on the side where the material sets the damping, which is why none of them has needed an aeroelastic model, and exposure is not what they lack: Opportunity accumulated about \(5\times10^8\) response cycles, more than a habitat with a ten-year design life would see, and nothing happened to it because its arrays were rigid. The absence of aeroelastic failures in two decades of missions therefore says little about the class, which has flown only as two small arrays of about 2 m, with no reported failure but also no measured loss factor to say how large their margin is.

\textbf{The structures that do belong are membranes, gossamer blankets and roll-out wings: the light, flexible structures on which large deployable areas for power, shelter, shading and communication will depend.} They are the structures of greatest interest for a sustained surface presence, and they are exactly the ones about which the uncertainty is greatest. The problem is therefore mostly anticipatory. The two flown arrays lie inside the class but are small, about 2 m across, and no failure is reported, so it is not a demonstrated mission risk today; it is chiefly technology development for the next generation of larger deployable areas. That fixes the justifiable level of spending and its time horizon, not its urgency.

\hypertarget{the-boundary-runs-through-the-design-space}{%
\subsubsection{The boundary runs through the design space}\label{the-boundary-runs-through-the-design-space}}

For the same reference membrane, varying only the mounting tension moves it across the boundary (Table~\ref{tbl:tension}).

\begin{longtable}[]{@{}lllll@{}}
\caption{Class membership of the reference membrane as a function of mounting tension, for two loss factors.\label{tbl:tension}}\tabularnewline
\toprule
\(T\) (N/m) & \(f_n\) (Hz) & \(Mf_n\) & margin, \(\tan\delta=0.01\) & margin, \(\tan\delta=0.05\) \\
\midrule
\endfirsthead
\toprule
\(T\) (N/m) & \(f_n\) (Hz) & \(Mf_n\) & margin, \(\tan\delta=0.01\) & margin, \(\tan\delta=0.05\) \\
\midrule
\endhead
1 & 2.4 & 0.21 & 27.9 inside & 5.6 inside \\
\rowcolor{tablestripe}10 & 7.7 & 0.65 & 8.8 inside & 1.8 inside \\
50 & 17.2 & 1.45 & 3.9 inside & outside (0.79) \\
\rowcolor{tablestripe}250 & 38.4 & 3.25 & 1.8 inside & outside (0.35) \\
\bottomrule
\end{longtable}

\textbf{The same structure is inside or outside the class depending on a loss factor that nobody has measured in this regime.} That is, today, together with the aerodynamic damping coefficient discussed above, the dominant uncertainty of Martian aeroelasticity: for a given design we do not know on which side of the boundary it lies. The uncertainty is not only of value (a factor of 5 between 0.01 and 0.05). As Section 2.1 showed, it is also of mechanism, since viscous and hysteretic loss differ by up to a factor of 16 across the natural frequencies of interest.

\hypertarget{two-roads-into-the-class}{%
\subsubsection{Two roads into the class}\label{two-roads-into-the-class}}

The criterion is a product, and \(Mf_n=\tfrac{1}{2\pi}\sqrt{kM}\): at constant stiffness it scales with the square root of the mass. Dividing the mass by 3 lowers the product by a factor of 1.73; by 10, by 3.16; by 30, by 5.48, which takes the rigid MER panels from 75 to 13.7 kg Hz/m², still outside. Crossing from 75 to 5.73 at fixed stiffness would require dividing the mass by about 170. \textbf{Lightening alone is not enough; entry into the class requires the stiffness to fall with the mass.} That is what distinguishes a tensioned structure from a rigid one, and it is exactly what large-area deployable architectures do: they are both lighter and more flexible.

A panel in bending follows a different law. Its natural frequency is \(f_n=(\beta_1L_c)^2/(2\pi L_c^2)\sqrt{D/\sigma}\), with plate stiffness \(D=Et^3/[12(1-\nu^2)]\) and \(\beta_1L_c=1.875\) for a cantilever. Since \(D\propto t^3\) and \(\sigma\propto t\), the frequency falls linearly with thickness, unlike that of a membrane, which does not depend on it. Hence

\[Mf_n\propto t^2\propto M^2\ \ \text{(bending)}\qquad\text{against}\qquad Mf_n\propto\sqrt M\ \ \text{(membrane at fixed stiffness)}.\]

In numbers, the rigid MER panels would need a 170-fold mass reduction at fixed stiffness, but thinning them by less than a factor of 3.6 is enough. \textbf{Moderate lightening by thinning crosses the boundary with far less effort, and it does so without anyone deciding to make the structure flexible: it happens on its own, as a side effect of chasing mass.} It is the most probable road into the class, and the least watched.

\hypertarget{where-the-regimes-change-reynolds-and-knudsen}{%
\subsubsection{Where the regimes change: Reynolds and Knudsen}\label{where-the-regimes-change-reynolds-and-knudsen}}

The 35-fold fall of the Reynolds number stays within one regime for a sharp-edged plate, whose drag coefficient is insensitive to \(\mathrm{Re}\) above about \(10^3\); both planets lie three to four orders of magnitude above that threshold (with the caveat that sensitivity reappears at very grazing incidence). For three-dimensional bodies the threshold depends on the geometry. Greeley et al. \citep{greeley_wind_1974} argued that flow over sharp-edged models becomes Reynolds-independent above about \(1.1\times10^4\) for cubes and \(7.9\times10^4\) for a hemisphere-cylinder; the Martian \(\mathrm{Re}=1.89\times10^4\) at \(L_c=1\) m exceeds the first by only a factor of 1.7 and lies below the second, so independence must be checked geometry by geometry.

The Knudsen number is different in kind, because it changes regime at the one place where the flow decides where to separate. With \(\lambda=7.6\)--9.8 μm, the edge of a 50 μm membrane sits at the values of Table~\ref{tbl:edge-kn}.

\begin{longtable}[]{@{}lll@{}}
\caption{Knudsen number on Mars at the reference scales of the edge of a 50 μm membrane (\(\lambda=7.6\)--9.8 μm).\label{tbl:edge-kn}}\tabularnewline
\toprule
Reference scale & \(\mathrm{Kn}\) on Mars & Regime \\
\midrule
\endfirsthead
\toprule
Reference scale & \(\mathrm{Kn}\) on Mars & Regime \\
\midrule
\endhead
thickness, 50 μm & 0.15--0.20 & transitional \\
\rowcolor{tablestripe}edge radius, about 25 μm & 0.30--0.39 & transitional \\
rounded edge, 200 μm & 0.04--0.05 & slip \\
\rowcolor{tablestripe}body, 1 m & \(1\times10^{-5}\) & continuum \\
\bottomrule
\end{longtable}

On Earth the same 25 μm edge gives \(\mathrm{Kn}\approx2.7\times10^{-3}\): two orders of magnitude of difference, exactly where separation is fixed. A group of order \(10^{-1}\) does not necessarily imply an effect of that order, so the size of the effect must be estimated. A first-order slip condition displaces the effective surface that fixes separation by a distance of order \(\lambda\), a fraction of order \(\mathrm{Kn}\) of the edge radius: tens of percent on Mars against three parts per thousand on Earth. Because the aerodynamic damping is linear in \(C_D\) at fixed geometry, a separation point displaced by that fraction enters the damping law at the same order. The order is arithmetic; the coefficient of order one that accompanies it has not been measured, and it is the error bar carried by every extrapolation.

Two qualifications keep this in proportion. It applies to membranes a few tens of micrometers thick; a lattice mast with 25 mm tubes has \(\mathrm{Kn}\approx4\times10^{-4}\), fully continuum. And the edge radius is a design decision, not a law: a 100 μm edge gives \(\mathrm{Kn}=0.098\), and a 250 μm bead lowers it to 0.039, where the problem practically disappears. That does not invalidate the analysis; it converts it into a design result. If thickening the edge restores similarity, that is a recommendation the framework delivers, not an assumption it hides.

The bead cannot help one case: a panel presented to the wind at high angle of attack, for which the dimension that governs shedding is no longer the chord but the thickness seen edge-on. A 3 mm panel gives \(\mathrm{Kn}=0.003\) (continuum), 1 mm gives 0.01, 300 μm gives 0.033 and 100 μm gives 0.10 (transitional). The same thinning that pushes a panel into the class therefore pushes its edge-on aerodynamics into the transitional regime: a thick panel is safe from both effects at once, and one thinned enough to enter the class does so precisely where \(\mathrm{Kn}\) stops being negligible. No reliable \(C_D(\mathrm{Kn},\alpha)\) or \(\mathrm{St}(\mathrm{Kn},\alpha)\) exists for this joint regime. Rarefied gas dynamics gives only a direction (slip tends to disorganize or delay periodic shedding and usually lowers \(C_D\) somewhat), because it was developed almost entirely for hypersonic flight \citep[Sec. 3.2]{companion_review}; for slow wind over thin edges there are no experimental or DSMC data and no mature framework from which to draw an order-of-magnitude estimate.

\hypertarget{what-terrestrial-facilities-reach}{%
\subsubsection{What terrestrial facilities reach}\label{what-terrestrial-facilities-reach}}

The facilities themselves are described in the companion review \citep[Sec. 3.3]{companion_review}. What matters here is only their position on the similarity map, summarized in Table~\ref{tbl:facilities}.

\begin{longtable}[]{@{}
  >{\raggedright\arraybackslash}p{(\columnwidth - 8\tabcolsep) * \real{0.13}}
  >{\raggedright\arraybackslash}p{(\columnwidth - 8\tabcolsep) * \real{0.22}}
  >{\raggedright\arraybackslash}p{(\columnwidth - 8\tabcolsep) * \real{0.22}}
  >{\raggedright\arraybackslash}p{(\columnwidth - 8\tabcolsep) * \real{0.22}}
  >{\raggedright\arraybackslash}p{(\columnwidth - 8\tabcolsep) * \real{0.22}}@{}}
\caption{Terrestrial and Martian-gas facilities placed on the similarity map: what each reproduces and what it misses.\label{tbl:facilities}}\tabularnewline
\toprule
Facility & Fluid and state & Scale and speed & Reproduces & Misses \\
\midrule
\endfirsthead
\toprule
Facility & Fluid and state & Scale and speed & Reproduces & Misses \\
\midrule
\endhead
Low-pressure tunnel, Tohoku \citep{anyoji_development_2009, anyoji_pressure-sensitive_2015} & air near 288 K, total pressure about 1--10 kPa, runs of about 1 s & rigid 50 mm chords, chord \(\mathrm{Re}\) from \(3.4\times10^3\) to \(10^5\), \(\mathrm{M}\) up to 0.71 & Martian \(\mathrm{Re}\), low-\(\mathrm{Re}\) separation on rigid bodies & \(M_R\), \(Q\), edge \(\mathrm{Kn}\), cold CO\(_2\), flexibility \\
\rowcolor{tablestripe}Ambient-pressure air tunnel \citep{greeley_wind_1974} & air at ambient pressure & up to about 40 m/s & geometry and sharp-edge flow & \(M_R\) (\(1.2\times10^{-3}\)) and \(\mathrm{Kn}\) (\(6.8\times10^{-4}\) at 100 μm) are terrestrial \\
Martian-gas chamber, AWTS \citep{merrison_environmental_2008} & CO\(_2\) at 600--1000 Pa, cryogenic & 0.4 m tunnel up to 40 m/s; inlet turbulence about 16\% (4\% with a double mesh) & \(\rho_f\), \(\mu\), \(\lambda\), hence \(M_R\) and edge \(\mathrm{Kn}\) & a model of order 1 m (2.5 times the tunnel diameter) \\
\rowcolor{tablestripe}AWTS-II, Aarhus \citep{holstein-rathlou_environmental_2014} & CO₂ or air, 0.1--1000 hPa; surfaces down to about 100 K & chamber 2.1 m × 10 m; about 18 m/s near 10 hPa; turbulence 10--20\% (about 5\% with double mesh) & \(\rho_f\), \(\mu\), \(\lambda\), hence \(M_R\) and edge \(\mathrm{Kn}\); dust; natural turbulence levels & uniform flow (up to 40\% variation), air temperature, speeds above about 20 m/s \\
MARSWIT, NASA Ames \citep{merrison_environmental_2008, alvarez_ripples_2025} & air or CO₂ mixture, about 5 mbar--1 bar, room temperature & 13 m boundary-layer tunnel, 1.2 × 0.9 m test section, up to 100 m/s at 5 mbar & \(\rho_f\), hence \(M_R\) and edge \(\mathrm{Kn}\); boundary-layer inflow & Martian temperature; a model of order 1 m \\
\rowcolor{tablestripe}Rarefied facilities and theory \citep{kustova_experimental_nodate, shapiro_thin-airfoil_2024} & terrestrial or monatomic gas & \(\mathrm{M}\) 0.8--7.0 with \(\mathrm{Kn}\le1.5\) (VU-1); thin-plate theory checked against DSMC down to chord \(\mathrm{Kn}\) of order one at \(\mathrm{M}\lesssim0.5\) & the rarefaction axis & low speed (\(\mathrm{M}\approx0.05\)) and edge \(\mathrm{Kn}\) of 0.1--0.4 \\
\bottomrule
\end{longtable}

Three observations follow from Table~\ref{tbl:facilities}. Low-pressure tunnels reach the Martian Reynolds number, but at a 50 mm chord and in the terrestrial fluid, so low-\(\mathrm{Re}\) separation on rigid bodies transfers while gas, temperature and density do not. Almost no Martian-gas chamber that reproduces the state can hold the model, and their turbulence intensity reaches only the lower end of the 0.15--0.30 that sets the buffeting amplitude of Section 2.1. And the rarefied facilities and the free-molecular thin-plate solution cover \(\mathrm{Kn}\) only at much higher speed or at chord-based values of order one, so the joint regime of low \(\mathrm{Re}\), low \(\mathrm{M}\) and edge \(\mathrm{Kn}\) of 0.1--0.4 remains unmeasured.

\hypertarget{the-conjunction-that-no-facility-reproduces}{%
\subsubsection{The conjunction that no facility reproduces}\label{the-conjunction-that-no-facility-reproduces}}

What governs light flexible structures on Mars is a conjunction: Martian fluid density, and with it \(M_R\) and \(Q\); thin-edge Knudsen numbers of 0.1--0.4; cold CO\(_2\); and a model of order 1 m in a wind of 5--44 m/s, the upper end being a design envelope derived from dust-devil migration speeds \citep{bickel_dust_2025}. The chambers that reproduce the Martian density at meter scale either cannot be cooled (MARSWIT) or cannot deliver a uniform flow above about 18 m/s with controlled air temperature (AWTS-II) \citep{holstein-rathlou_environmental_2014}.

\textbf{Closing this gap does not require one facility that reproduces everything, but it does require flow at Martian density.} Because \(\mathrm{Ca}_s\) and \(\mathrm{De}_s\) transfer exactly, the whole Martian difference is concentrated in the fluid, and part of it can be separated out. Vacuum modal identification gives the structure without the added-mass contamination of terrestrial air (11.5 times the dry mass); a measured \(\tan\delta\) fixes the material side of the class boundary; and a 250 μm edge bead takes the membrane edge out of the transitional regime. What cannot be separated out is the fluid acting on the moving structure: the added mass of the real geometry at Martian density, its aerodynamic damping at the reduced velocities at which it resonates, and the coupled, amplitude-dependent response. Those are the quantities that sub-meter flexible models in MARSWIT or AWTS-II have to deliver. The decomposition narrows what such a facility must reproduce; it does not remove the need for it. Kinetic simulation of sharp edges and edge-on panels adds to this only for designs that cannot avoid those features. Section 2.3 draws from this decomposition the conclusions about which tests and models remain necessary, and about the question that remains open.

\hypertarget{implications-for-experimental-design-and-model-transfer}{%
\subsection{Implications for Experimental Design and Model Transfer}\label{implications-for-experimental-design-and-model-transfer}}

Sections 2.1 and 2.2 established that the Martian atmosphere does not make the response of a light structure small, and that the structures exposed to that response are membranes and other light, flexible elements. Before deciding which tests and models are worth their cost, one more question must be answered: what actually breaks such a structure? The answer is not the intuitive one, and the reasoning that looks sound and is not is told first, because the same error reappears in other forms. The subsection then turns the results into a rule for transferring terrestrial knowledge and a classification of tests, and it ends with the question that the analysis leaves open.

\hypertarget{what-seemed-to-be-the-threat-high-cycle-fatigue}{%
\subsubsection{What seemed to be the threat: high-cycle fatigue}\label{what-seemed-to-be-the-threat-high-cycle-fatigue}}

The reference membrane operates on Mars at \(Q\approx14\) with \(f_n=7.7\) Hz. Over one sol (88 775 s) that gives about 680 000 cycles, against a single thermal cycle. Small amplitude, little damping, an enormous cycle count and stress concentration at the hinges: this is textbook territory for high-cycle fatigue. It was a clean inference, and it turned out to be false for two independent reasons.

\hypertarget{first-reason-the-alternating-stress-cannot-damage-a-tensioned-membrane}{%
\subsubsection{First reason: the alternating stress cannot damage a tensioned membrane}\label{first-reason-the-alternating-stress-cannot-damage-a-tensioned-membrane}}

The linear model predicts a resonant amplitude of 16.6 cm over a 1 m span. That would require a strain of 6.8\% and a tension increment of 8477 N/m, which is 848 times the mounting tension. It is impossible: the membrane stiffens and detunes itself. This is a geometric negative feedback, not a strength limit of the material.

Imposing the detuning condition \(\Delta T/T=2\zeta_{tot}\) at lock-in (\(\zeta_{tot}=0.1179\) at 38.4 m/s), the self-limited amplitude is \(\delta=2.77\) mm, 0.28\% of the span, and the alternating stress is

\[\Delta\sigma=2\zeta_{tot}\,\frac{T}{t}=47\ \text{kPa},\]

0.02\% of the 231 MPa ultimate strength; with a stress-concentration factor of 10 at the hinge, 0.2\%. As a joint load it is 2.4 N per meter of edge.

Raising the tension does not change this. At lock-in the aerodynamic damping becomes independent of tension, \(\zeta_a=\rho_fC_DL_c/(4\pi\,\mathrm{St}\,M)=0.1129\), because the lock-in speed scales as \(\sqrt T\) and \(\zeta_a\propto U/\sqrt T\), and the two cancel. The alternating stress then grows as \(T\), but the lock-in speed grows as \(\sqrt T\): at 1 N/m lock-in occurs at 12.2 m/s with \(\Delta\sigma=4.7\) kPa; at 10 N/m, at 38.4 m/s with 47 kPa; at 25 N/m it would need 60.8 m/s and at 250 N/m, 192 m/s, both unreachable. Choosing the tension so that lock-in falls exactly on the 44 m/s design gust envelope of Section 2.2 gives the absolute ceiling, \(\Delta\sigma=62\) kPa, 0.027\% of the ultimate strength.

The argument is one of scale, not of parameters. Substituting the lock-in damping and \(T=2M(\mathrm{St}\,U)^2\) gives

\[\Delta\sigma\approx\frac{2q\,C_D\,\mathrm{St}}{\pi}\,\frac{L_c}{t}.\]

\textbf{The alternating stress is the dynamic pressure multiplied by the slenderness.} On Mars \(q\) is 1--3 Pa at mean wind and at most about 20 Pa at the design gust. With \(L_c/t=2\times10^4\) that gives tens of kilopascals. Reaching the fatigue threshold of a polymer, tens of megapascals, would require \(L_c/t>10^6\), which no structure has. This law passes through neither lock-in nor the linear model, and it is what carries the conclusion.

\textbf{Martian wind cannot fatigue a reasonably tensioned membrane in tension. The margin is three to four orders of magnitude, and no combination of tension, thickness or Martian wind speed changes it.} Section 2.1 added that at mean wind the reference membrane does not even reach lock-in, so the true stresses are lower still.

The conclusion has a boundary, and it matters. A slender aluminum mast (3 m high, 25 mm radius, 1 mm wall) under \(q=3\) Pa deflects 0.56 mm statically; amplified, its tip moves 8--22 mm, and a 20 mm tip deflection means a root stress of 11.7--15.6 MPa against a fatigue limit of about 70 MPa, a margin of 4.5--6, not of three orders. The mast lies outside the class (\(Mf_n\approx46\) kg Hz/m²): its damping is structural and its \(Q\) could be 100--250, which worsens the margin, while its response to gusts is quasi-static, which improves it. The two effects are large and of opposite sign, so this case needs its own calculation. \textbf{For slender elements in bending, the margin is a factor of about 5: still a margin, but one that must be verified case by case and cannot be declared closed.}

\hypertarget{second-reason-the-cycle-count-was-not-what-it-seemed}{%
\subsubsection{Second reason: the cycle count was not what it seemed}\label{second-reason-the-cycle-count-was-not-what-it-seemed}}

The figure of 680 000 cycles per sol assumes that the structure oscillates at its natural frequency all day, which is true only if the response is narrow-band. Filtering the wind spectrum through the mechanical transfer function and the aerodynamic admittance,

\[S_x(f)=|H(f)|^2\chi^2(f)S_p(f),\qquad |H(f)|^2=\frac{1}{k^2\left[\left(1-(f/f_n)^2\right)^2+\left(2\zeta_{tot}f/f_n\right)^2\right]},\]

with \(S_p\approx(\rho_fC_D\bar U)^2S_u(f)\), a von Kármán spectrum \(S_u\) normalized by the integral scale \(L_u\), and Vickery's admittance \(\chi^2=[1+(2f\sqrt A/\bar U)^{4/3}]^{-1}\), the Rice crossing rate \(\nu_0=\sqrt{m_2/m_0}\) comes out between 0.55 and 5 Hz across the whole plausible sweep of mean wind (11--18 m/s), integral scale (10--1000 m) and admittance, and never at 7.69 Hz. The defensible value is about 1 Hz, that is, \textbf{about \(10^5\) cycles per sol}, and the resonant fraction of the variance is only 2--4\%: \textbf{the membrane follows the gusts quasi-statically; it does not ring at its natural frequency.} The peak of the turbulence spectrum sits at \(\bar U/L_u\approx0.075\) Hz, almost two decades below \(f_n\), where \(|H|^2\) is large, so the energy of the forcing and the gain of the structure barely overlap. Two inputs are assumed rather than measured: the spectrum above the 1--2 Hz resolved by flight anemometers, which is extrapolated, and the damping at \(f_n\), the quasi-steady value of Section 2.1. Less damping or more energy near \(f_n\) would raise the resonant fraction; at 2--4\% the margin before it governs the cycle count is wide, but it rests on those two inputs.

The only genuinely narrow-band mechanism at \(f_n\), lock-in, requires speeds that Mars does not supply at high tension and that mean-wind stiffening removes at low tension (Section 2.1). Even where it occurred, it would last only the 10--100 s of a vortex passage: about 770 cycles per encounter, not \(10^5\). Those cycles would be fully developed, since the response settles in \(Q/(\pi f_n)=0.18\) s at lock-in, 55--550 times shorter than a passage. What remains open is the rate of such encounters at a given site, without which the per-encounter figure cannot be converted into accumulated damage.

\hypertarget{the-earthmars-comparison-of-fatigue-comes-out-reversed}{%
\subsubsection{The Earth--Mars comparison of fatigue comes out reversed}\label{the-earthmars-comparison-of-fatigue-comes-out-reversed}}

With each planet at its own lock-in condition, the total damping is 0.651 on Earth and 0.1179 on Mars, the self-limited amplitude 6.50 and 2.77 mm, the alternating stress 260 and 47 kPa, and the natural frequency 2.37 and 7.69 Hz. With Basquin's law and Miner's rule the damage rate scales as \(\nu_0\Delta\sigma^m\), so

\[\frac{\text{damage on Earth}}{\text{damage on Mars}}=\frac{\nu_{0,\oplus}}{\nu_{0,M}}\left(\frac{\Delta\sigma_\oplus}{\Delta\sigma_M}\right)^m=0.174\times5.53^m,\]

which is 29 for \(m=3\) and 890 for \(m=5\). The stress ratio enters to the power \(m\) and always favors Mars; the ratio of crossing rates goes the other way but only to the first power, so the sign could reverse only for \(m<1\), outside any real structural material. The calculation combines lock-in stresses with buffeting crossing rates; that mixture is declared, and its bias is conservative for the conclusion. \textbf{Mars is the benign regime for fatigue.} One cannot hold at the same time that Earth's air overdamps the structure and that Mars is where the fatigue problem lies: they are the same calculation, and it comes out the other way.

\hypertarget{what-does-survive-displacement-driven-wear}{%
\subsubsection{What does survive: displacement-driven wear}\label{what-does-survive-displacement-driven-wear}}

Stress vanishes with density; displacement much less so, because the self-limited amplitude scales as \(\sqrt{\zeta_{tot}}\) while the stress scales as \(\zeta_{tot}\). That is where the real failure mode lies. An edge slope \(\theta=\delta\pi/L_c\) of 0.16--0.35° from the buffeting amplitudes of Section 2.1 (0.50° by the lock-in route) turns into sliding at every hinge and joint; Table~\ref{tbl:fretting} gives the sliding amplitude at \(\theta=0.22°\).

\begin{longtable}[]{@{}lll@{}}
\caption{Sliding amplitude at a hinge for an edge slope \(\theta=0.22°\), by hinge radius.\label{tbl:fretting}}\tabularnewline
\toprule
Hinge radius & Sliding amplitude & Regime \\
\midrule
\endfirsthead
\toprule
Hinge radius & Sliding amplitude & Regime \\
\midrule
\endhead
1 mm & 3.9 μm & partial slip \\
\rowcolor{tablestripe}3 mm & 12 μm & fretting \\
5 mm & 19 μm & fretting \\
\rowcolor{tablestripe}10 mm & 39 μm & fretting \\
\bottomrule
\end{longtable}

At \(10^5\) cycles per sol, ten Earth years (3555 sols) accumulate \(3.6\times10^8\) cycles and, at a 5 mm hinge, \textbf{about 27 km of accumulated rubbing} (four times the amplitude per cycle); with the lock-in amplitudes the figure is about 60 km. Either way, with abrasive Martian dust held electrostatically in the contact, no possible lubricant and no maintenance, this is wear that has to be analyzed, not dismissed.

\textbf{Here, and only here, the Earth--Mars direction inverts}, because wear scales with \(\delta\cdot\nu_0\): on Earth \(6.50\ \text{mm}\times0.195\ \text{Hz}=1.27\) mm/s, on Mars \(2.77\ \text{mm}\times1.12\ \text{Hz}=3.10\) mm/s, so \textbf{Mars is 2.4 times worse}. As in the fatigue comparison, this combines lock-in amplitudes with buffeting crossing rates, and the mixture is declared. It is not a spectacular factor, but it is the one mechanism in which Mars loses, and it does not depend on a stress that does not exist.

It may also be the true sizing criterion. An edge misalignment of 0.22--0.50° is 5--12\% of the beamwidth of an X-band high-gain antenna, and catastrophic for an optical instrument. What might look like an operational symptom, recoverable by an attitude correction, is with these numbers a first-order design criterion.

\textbf{Martian wind does not break a tensioned membrane; it wears it. The failure mode that sizes the design is fretting at hinges and joints, and the pointing loss that comes with it, not tension fatigue.} That statement is a property of membranes tensioned and fixed along their whole perimeter. A cantilevered panel or a deployed mast has no equivalent reaction path: its free end moves without generating an appreciable stiffening force, so neither the stress ceiling nor the mean-wind self-stiffening of Section 2.1 is inherited. Outside the membrane family, class membership still applies (Section 2.2), but neither the magnitude of the response nor the absence of a stress ceiling can be assumed.

\hypertarget{dust-the-term-that-detunes-the-model}{%
\subsubsection{Dust: the term that detunes the model}\label{dust-the-term-that-detunes-the-model}}

A 50 μm dust layer at 1500 kg/m³ weighs 75 g/m², as much as the membrane itself (71 g/m²). A 10 μm layer (15 g/m²), the load that merely darkens an array optically, already lowers the natural frequency by 7.8\% (to 7.09 Hz) and raises \(Q\) to 15.6; a 50 μm layer lowers it by 27\% (to 5.60 Hz) and raises \(Q\) to 19.0. The half-power bandwidth, \(2\zeta_{tot}\), is only 7.5--11.6\% over the range of mean winds, so the resonance prediction moves most of its own width before dust becomes a power problem.

Dust also moves a structure on the class map, because it enters the wet mass. At constant stiffness \(Mf_n\propto\sqrt M\) and \(\zeta_a\propto1/\sqrt M\), so a deposit pushes a structure towards the boundary, not away from it: the 50 μm layer raises the product of the reference membrane from 0.65 to 0.89 kg Hz/m², 37\% closer, and at \(\tan\delta=0.05\) cuts its margin from 1.8 to 1.3. Class membership is not a fixed property of a design; it drifts with the deposit.

The lighter the structure, the stronger the effect, and the structures of greatest interest are the lightest. A 12.5 μm polyimide film weighs about 18 g/m². A 10 μm deposit nearly equals it, and a 50 μm deposit multiplies its wet mass by 3.4 and lowers its natural frequency by 46\%. For such films dust plays the part that air plays on Earth: it becomes the dominant term of the modal mass, and the dynamics are those of the deposit as much as those of the film.

Outside the class the deposit is a small fraction of the mass, 3\% for the rigid MER panels, but its 1.5\% frequency shift is of the order of the 1\% half-power bandwidth of a structure damped by its material at \(\zeta_s=0.005\). Its consequence is small only because the wind does not force these structures near their natural frequency, not because the shift is small.

A further mechanism is more serious. Dust does not settle uniformly. A square membrane has degenerate mode pairs, (1,2) and (2,1), and a mass asymmetry of a few percent splits them by 1--3\%, inside the bandwidth, where the pair overlaps and couples instead of resolving into two resonances. That is not recoverable by re-identifying parameters, because classical aerodynamic kernels are written for a given mode shape: if the modal basis drifts, the calibrated transfer function belongs to a mode that no longer exists. On a curved structure the asymmetry is not even random. Dust collects where gravity and the local flow leave it, in the valleys of a hypar, around the base of a dome, in the folds of a fan-fold array, and it does not stay there: convective vortices lift and redeposit it \citep{charalambous_vortex-dominated_2021}, so the distribution changes over a season and from one vortex passage to the next. The mass of a light structure on Mars is a state variable of the problem, not one of its parameters, and any architecture that relies on model-based control or structural health monitoring needs a modal Monte Carlo study with a time-varying, geometry-driven deposit.

Dust acts through two channels besides mass. As roughness, it changes where the flow separates on a curved surface at the Martian Reynolds number \citep[Sec. 3.1]{companion_review}. And by accreting on an edge it changes the edge geometry on which the Knudsen argument of Section 2.2 rests: the bead that is designed is not the bead that is in service.

The triboelectric pressure, by comparison, is negligible: even at the Paschen breakdown limit at 6 mbar (\(E\approx25\) kV/m, an upper bound), \(\tfrac12\varepsilon_0E^2=0.0028\) Pa, 0.23\% of a dynamic pressure of 1.21 Pa. Dust matters through mass, not pressure.

\hypertarget{where-the-thin-atmosphere-does-buy-safety-flutter-and-galloping}{%
\subsubsection{Where the thin atmosphere does buy safety: flutter and galloping}\label{where-the-thin-atmosphere-does-buy-safety-flutter-and-galloping}}

Everything so far concerns forced response. Flutter is a question of stability, and it is governed by the mass parameter \(\mu_m=\rho_fL_c/\sigma\): 16.9 on Earth, well inside the flutter-prone regime, and 0.28 on Mars, far from it. Dust lowers it further, to 0.137. \textbf{Here the intuition ``thin atmosphere, safe structure'' is correct, but through stability, a mechanism entirely different from the forced response to which it is usually applied. The risk migrates; it does not grow.}

Galloping is a second threshold instability, self-excited by negative aerodynamic damping and requiring no coincidence of frequencies. By the Glauert--Den Hartog criterion, with \(a_1=dC_L/d\alpha+C_D<0\) the system is unstable above

\[U_{gallop}=\frac{4M\zeta_s\,\omega_n}{\rho_f\,|a_1|}.\]

The damping that appears is structural, not total, because the whole aerodynamic term is already inside \(a_1\) and only the material is left to stabilize. With \(M\) and \(\zeta_s\) nearly independent of \(\rho_f\), \(U_{gallop}\propto1/\rho_f\), \textbf{without the cancellation that protects the forced response}: like \(\mu_m\), the onset speed should rise by a factor of the order of 60 on Mars. Two conditions empty that protection of quantitative content today. The derivative \(a_1\) is exactly the kind of coefficient that cannot be estimated in the edge-Knudsen regime of Section 2.2: the sign of its scaling is known, its value is not. And past onset the amplitude is not self-limited by the geometric mechanism of membranes; it saturates through the nonlinearity of \(a_1(\alpha)\) at large angles, a different and unquantified mechanism, so a large margin on the onset speed does not imply a benign consequence. Low probability and high consequence call for screening, not characterization.

\hypertarget{the-open-door-aerodynamic-damping-and-the-aeroelastic-kernels}{%
\subsubsection{The open door: aerodynamic damping and the aeroelastic kernels}\label{the-open-door-aerodynamic-damping-and-the-aeroelastic-kernels}}

Every result of this section passes through one quantity that the analysis has estimated but not measured: the aerodynamic damping. The class is defined by it exceeding the structural damping, and inside the class it sets the quality factor, the resonant and self-limited amplitudes, the edge slope that drives fretting and the class boundary itself, though not all in the same direction. On Earth an error of a factor of 2 in it leaves a light membrane overdamped (\(Q=0.91\)) and changes nothing that matters. On Mars it is an error of up to a factor of 2 in amplitude and in wear, and an error of sign is the difference between a forced response and an instability.

The coefficient used here is the simplest one available: the quasi-steady linearization of the drag of a plate facing the wind, \(c=\rho_fC_DU\) per unit area. Three independent reasons keep it from being more than a scale.

The first is the reduced velocity. The quasi-steady model holds when the flow readjusts within a cycle of the motion, which requires \(U/(f_nL_c)\) well above 10. The background part of the buffeting response, which carries 96--98\% of its variance, lies near the peak of the turbulence spectrum at about 0.075 Hz, a reduced velocity of order 200, and there the quasi-steady forcing is sound. The resonant part, and the damping that limits it, lie at 1.3--5, where unsteady aerodynamic derivatives replace the quasi-steady ones and can be larger, smaller or of the opposite sign; near lock-in the wake can feed energy into the motion, so the net fluid damping is not known even in sign, and the self-limited amplitude of 2.77 mm uses the quasi-steady value. The reduced velocity of lock-in is itself a coefficient of the geometry. An inflated ETFE hexagonal membrane tested at 20° incidence locked in at \(U/(fL)=1.95\): its total damping, which had risen from 0.18 to 0.54 with wind speed as the quasi-steady picture predicts, fell to 0.41, and its displacement rose by 220\% \citep{li_flow_2025}. A shedding Strouhal number of 0.2 places lock-in at a reduced velocity of 5; if the reference membrane locked in at 1.95 instead, the self-consistent crossing of Section 2.1 would fall near 38 m/s, inside the design envelope, rather than at about 600 m/s.

The second reason is geometry. Drag-based damping belongs to a plate whose motion is along the wind. A membrane in a roof, a dome or an inflated hypar moves normal to a flow that runs along its surface, and its aerodynamic damping comes from the change of the pressure distribution with the motion, not from drag. In a terrestrial tunnel the aerodynamic damping of a closed ETFE saddle fell from 3.43\% to 0.37\% as \(\mathrm{Re}\) quadrupled, with a trend towards zero \citep{qin_fluidstructure_2026}. A curved body at the Martian Reynolds number lies below the independence threshold of a hemisphere-cylinder (Section 2.2), so its coefficient can change with \(\mathrm{Re}\) as well, and no terrestrial value transfers without that check.

The third reason is the state about which the model is linearized. At mean wind the tension induced by the wind exceeds the mounting tension (Section 2.1), and the stiffness has been corrected for it; the aerodynamics have not. A bulged membrane carrying a deposit that has shifted and split its modes is not the flat plate with a fixed mode shape for which the classical aerodynamic kernels are written.

One property of the Martian problem works for the kernels rather than against them. With an added mass of 0.19 times the dry mass, against 11.5 on Earth, the coupling is weak: the modes in vacuum are close to the modes in Martian air, and representing the structure by its vacuum modes loaded through an aerodynamic kernel is better justified on Mars than in a terrestrial tunnel, where the air reshapes the modes it acts on. The framework of the classical kernels is therefore more appropriate on Mars than on Earth; what is unknown is their coefficients, and the class is precisely where those coefficients carry the result. One of them lies beyond any test on a rigid or forced model: the width of the lock-in range, which in vortex-induced vibration narrows as the mass ratio rises, depends on \(M_R\), and only flow at Martian density reproduces it.

What remains is a question that the dimensional analysis can pose but cannot close: \textbf{how much, and with what sign, does a Martian atmosphere damp a light structure at the reduced velocities at which it resonates?} It splits into two parts of different nature. The linear unsteady aerodynamic derivatives of a given geometry, with its added mass and its reduced velocity of lock-in, are coefficients of the flow at a given Reynolds number and reduced velocity, independent of the mass of the structure: resolved CFD can compute them, and a model forced to oscillate in a tunnel that matches the Martian Reynolds number can measure them, in terrestrial air if need be. The coupled, amplitude-dependent part (the width of lock-in, the self-limitation and the mean-wind state about which everything is linearized) depends on \(M_R\), and only a flexible model in flow at Martian density can show it. The density cancellation of Section 2.1 survives any answer, because unsteady aerodynamic damping at a given reduced velocity still scales as \(\rho_fU\); the numbers obtained with \(C_D\) in its place, the quality factor of 14.6, the class boundary, the amplitudes and the wear, are what the answer will revise. This is the open door of the analysis, and it is where the computational and experimental capability whose scarcity the companion review documents \citep[Secs. 3.3, 5.3]{companion_review} is actually needed.

\hypertarget{the-transfer-rule-where-each-uncertainty-lives}{%
\subsubsection{The transfer rule: where each uncertainty lives}\label{the-transfer-rule-where-each-uncertainty-lives}}

The dimensional analysis did not deliver the physical answer; the quality factor \(Q\), which is not a classical group, did (Section 2.1), within the limits just stated. What the analysis delivered, and what was asked of it, is where the uncertainty of each mechanism lives. There are eight places it can live, and each prescribes a different kind of effort (Table~\ref{tbl:transfer}).

\begin{longtable}[]{@{}
  >{\raggedright\arraybackslash}p{(\columnwidth - 4\tabcolsep) * \real{0.36}}
  >{\raggedright\arraybackslash}p{(\columnwidth - 4\tabcolsep) * \real{0.28}}
  >{\raggedright\arraybackslash}p{(\columnwidth - 4\tabcolsep) * \real{0.36}}@{}}
\caption{Transfer rule: where the uncertainty of each mechanism lives, and the effort it calls for.\label{tbl:transfer}}\tabularnewline
\toprule
If the governing quantity\ldots{} & \ldots then & Correct effort \\
\midrule
\endfirsthead
\toprule
If the governing quantity\ldots{} & \ldots then & Correct effort \\
\midrule
\endhead
does not change between planets (\(\mathrm{Ca}_s\), \(\mathrm{De}_s\), \(\nu\)) & terrestrial characterization transfers exactly & none; test on Earth \\
\rowcolor{tablestripe}changes but cancels in the quantity of interest (\(\rho_f\) in \(X_{res}\)) & the scaling is exact despite the change & none for the scaling; the absolute value inherits the damping coefficient \\
changes with a large, monotonic margin (\(\mu_m\), \(\mathrm{Ca}_f\), \(U_{gallop}\)) & closed by margin & one-line screening \\
\rowcolor{tablestripe}changes within one regime (\(\mathrm{Re}\), 35-fold, for a sharp-edged plate) & the terrestrial coefficient transfers & verify the threshold, geometry by geometry \\
changes regime (\(\mathrm{Kn}\), from \(10^{-3}\) to \(10^{-1}\) at a thin edge) & no terrestrial datum transfers & new physics, local to thin edges: kinetic simulation and low-density testing together \\
\rowcolor{tablestripe}is a coefficient of the material or of the atmosphere (\(\tan\delta\), thermal expansion, \(I_u\) in the resonant band) & not a similarity problem & measure it: coupon, vacuum, flight records \\
is a coefficient of the flow around the moving structure (aerodynamic damping at the resonant reduced velocity, added-mass factor \(\Gamma\), admittance, reduced velocity of lock-in, \(a_1\)) & not a similarity problem, and it needs flow & resolved CFD or forced-model tests at the Martian \(\mathrm{Re}\); flexible models at Martian \(M_R\) for the coupled part \\
\rowcolor{tablestripe}lies outside the framework (stability after onset, tribology, tear propagation) & more precision here does not help & a different framework \\
\bottomrule
\end{longtable}

Terrestrial results from the literature transfer under the same rule: as coefficients or mechanisms within a regime, never as states. A low-pressure tunnel supplies low-\(\mathrm{Re}\) separation on rigid bodies but nothing on \(M_R\), \(Q\) or the edge (Section 2.2); a Martian-gas chamber supplies the state but not the flow over a full-scale flexible model. The flow coefficients of the seventh row of Table~\ref{tbl:transfer} can come from either kind of facility, or from resolved CFD; the coupled response comes only from flow at Martian density.

\hypertarget{which-tests-are-valid-and-which-are-not}{%
\subsubsection{Which tests are valid, and which are not}\label{which-tests-are-valid-and-which-are-not}}

The transfer rule sorts the tests.

\begin{itemize}
\tightlist
\item
  \textbf{Modal identification of the structure belongs in vacuum, not in terrestrial air.} With an added mass of 11.5 times the dry mass on Earth against 0.19 on Mars, a modal test of the reference membrane in terrestrial air measures the entrained air, not the structure, and at \(Q=0.91\) it does not even show a resonance to identify; a terrestrial wind tunnel in air used as a substitute for the Martian dynamic response is worse than no test, because it produces numbers that look valid. Vacuum gives the structure itself, which is the same on both planets, but Mars is not vacuum: the Martian added mass lowers the natural frequency of the reference membrane from 8.39 to 7.69 Hz, by 8.3\%, of the order of the half-power bandwidth, so the step is first order, negligible for the heavier members of the class (below 2\% of the mass of the Phoenix array) and dominant for the lightest films. The added-mass factor \(\Gamma\) of the real geometry cannot be obtained in vacuum: it needs a computation checked against a modal test at reduced pressure, where a sweep of chamber pressure separates the fluid from the structure. Membranes tested in air and in vacuum bracket the Martian response \citep[Sec. 4.2]{companion_review}; the vacuum end is the right reference for the structure, and the step from it to Mars is a fluid quantity.
\item
  \textbf{The loss factor of the material needs one coupon, not a facility.} Dynamic mechanical analysis of a laminate coupon in vacuum at 150--300 K and 1--40 Hz fixes both the value and the mechanism of \(\tan\delta\), the quantity that dominates the declared width of the class boundary; it takes days and needs no Martian atmosphere, which makes it disproportionately cheap for what it resolves. It fixes the material, not the assembly: the damping of a deployed structure also includes friction at its joints, the same micro-slip that drives fretting, which is measured on the assembly in vacuum, and the one non-aerodynamic damping of a membrane assembly in the literature already lies above the band (Section 2.2).
\item
  \textbf{The wind in the resonant band can be mined from existing data.} The anemometers of InSight and MEDA deliver of the order of 1--2 Hz, whereas the reference natural frequency is 7.7 Hz, so the forcing in the resonant band is not in the flight record and must at present be extrapolated. Reanalysis of the Perseverance microphone record together with MEDA requires no mission and no hardware, and it also delivers the turbulence intensity that now sets the buffeting amplitude, the edge slope and the fretting.
\item
  \textbf{Hinge tribology is the one irreducible experiment.} Fretting is the defensible failure mode, the only one in which Mars is worse than Earth, and it has no predictive model; it lies outside the dimensional framework altogether, because it is tribology, not aeroelasticity, and no amount of fluid--structure simulation closes it. It needs a micro-sliding tribometer in CO\(_2\) at about 6 mbar with a regolith simulant, thermal cycling over more than 100 K and an amplitude sweep of 4--40 μm up to \(10^8\)--\(10^9\) accelerated cycles, and it also delivers the hinge-radius criterion, the direct design lever on the sliding amplitude. It needs a chamber but no flow, and suitable environments exist: the AWTS of Merrison et al. \citep{merrison_environmental_2008} holds 600--1000 Pa of CO\(_2\) with controlled injection of a Martian-analog dust of about 2 μm, and its successor AWTS-II adds plate temperatures from about −150 to 50 °C, roughly one cycle of more than 100 K per day \citep{holstein-rathlou_environmental_2014}; both have terrestrial gravity.
\item
  \textbf{The nonlinear membrane model is standard technology.} A membrane finite-element model with von Kármán stiffening, or a weakly coupled fluid--structure model, with an edge tensioner of finite stiffness under mean plus fluctuating load, is what turns the scaling results into design amplitudes, edge slopes and wear. Its quasi-steady forcing is adequate for the background part of the response, 96--98\% of the variance at reduced velocities of order 200. It is not established for the resonant part and its damping, at reduced velocities of 1.3--5, nor for a curved geometry below its Reynolds-independence threshold; those inputs belong to the open door above, and resolved CFD is the natural tool for them.
\item
  \textbf{Rarefaction is local and conditional on geometry, and its simulation and testing go together.} The body of a light structure is a continuum (\(\mathrm{Kn}\sim10^{-5}\)); rarefaction reaches only thin edges and panels seen edge-on, where a group changes regime and no terrestrial correlation transfers. A 250 μm bead takes a membrane edge from the transitional regime (0.39) to the slip regime (0.039), where continuum CFD with slip conditions is adequate. Kinetic simulation of \(C_D(\mathrm{Kn},\alpha)\) and \(\mathrm{St}(\mathrm{Kn},\alpha)\), by DSMC or a kinetic solver, which would also deliver the galloping derivative \(a_1\), is needed only if the design requires a sharp edge or semi-rigid panels thinner than about 300 μm that cannot be thickened. Where it is needed it cannot be placed ahead of the experiment: in a regime without data or mature theory a simulation can bound the effect only once a low-density test with flow anchors it, and DSMC at \(\mathrm{M}\approx0.05\) is dominated by statistical noise. Simulation and test are two halves of one campaign.
\end{itemize}

This places, rather than removes, the recommendations with which the companion review closes its treatment of facilities, lightweight structures and coupled fluid--structure interaction \citep[Secs. 3.3, 4.2, 5.3]{companion_review}. A flexible model tested in a low-density CO\(_2\) tunnel at matched \(\mathrm{Ca}_f\) and \(\mu^*\) is the definitive benchmark for a coupled solver, and the analysis gives it a precise role. It is not needed for each design, which the measurements and design decisions of this section largely place. It is needed once for each family of geometries (a flat tensioned membrane, a dome, a hypar, a fan-fold array), because it is the only test that can check the premises on which every number of this section rests: the aerodynamic damping at the reduced velocities of resonance and at the Martian mass ratio, the reduced velocity of lock-in, the mean-wind stiffening and the geometric self-limitation, and the declared mixture of lock-in amplitudes with buffeting crossing rates. The analysis also specifies it. A sub-meter model suffices, because \(\mathrm{Ca}_s\) and \(\mathrm{De}_s\) transfer exactly; the test must reproduce \(M_R\) and the Reynolds number, record deformation and modal frequency synchronously under mean wind plus a controlled gust, and characterize the model in vacuum first, so that the fluid part can be separated from the structure; it need not reproduce the Mach number, nor address tension fatigue or triboelectric loads. Without it, this section remains a scaling argument with stated premises, not a validated model.

Equally important is what the analysis shows to carry no information about the class, because it is where effort is most easily spent by inertia: refining \(\mathrm{Ca}_f\) as a severity indicator (it governs forcing, not response); more precision in \(\mathrm{Re}\) (the plate drag coefficient is insensitive to it three to four orders above the threshold); aeroelastic modeling of the rigid hardware already flown (it lies 13--21 times outside the class, so studying it yields no evidence about the class; the fan-fold arrays of Phoenix and InSight lie inside it, and the Phoenix image and the InSight seismic records are worth mining for their modes); terrestrial air-tunnel testing as a substitute; compressibility; tension fatigue of tensioned membranes; and triboelectric effects on the aerodynamic load.

\hypertarget{four-design-decisions-that-erase-expensive-questions}{%
\subsubsection{Four design decisions that erase expensive questions}\label{four-design-decisions-that-erase-expensive-questions}}

Four design decisions, each of negligible cost, narrow what the tests above have to investigate for a given design.

\begin{enumerate}
\def\labelenumi{\arabic{enumi}.}
\tightlist
\item
  \textbf{High tension}, \(T\gtrsim250\) N/m (a prestrain of 0.2\%). It puts lock-in at 192 m/s, removing it from the Martian wind envelope, and keeps it out (at 75 m/s) even if the real geometry locks in at a reduced velocity nearer 2 than 5. It also removes the nonlinear coupling with the mean wind (\(\Delta T/T=4\times10^{-4}\) at 15 m/s). It is not free: it raises \(Mf_n\) from 0.65 to 3.25, closer to the boundary, and raises \(Q\) from 14.6 to 46, because tensioning does not damp. If \(\tan\delta\) turns out to be 0.05, this tension also takes the membrane out of the class, but that must be measured, not assumed.
\item
  \textbf{An edge bead of at least 250 μm.} It lowers the edge Knudsen number from 0.39 to 0.039, taking the membrane edge into the slip regime, where continuum CFD with slip conditions applies and kinetic simulation is no longer needed for this family.
\item
  \textbf{A compliant edge tensioner.} The daily temperature swing exceeds 100 K, and with an expansion coefficient of about \(20\times10^{-6}\) K\(^{-1}\) (an order-of-magnitude value, not measured in this regime) the thermal strain is about \(2\times10^{-3}\), two orders of magnitude above the aerodynamic strain at lock-in (\(1.9\times10^{-5}\)). With a rigid edge that would mean a thermal tension increment of 250 N/m, 25 times the base tension. Keeping the thermal drift below the aerodynamic budget requires \(k_{boom}\ll1.2\times10^3\) N/m², which is what solar sails and sunshades already do.
\item
  \textbf{No thinning of rigid panels without recomputing \(Mf_n\).} This avoids accidental entry into the class through \(Mf_n\propto t^2\), and with it the edge-on Knudsen gap of Section 2.2, which no bead can fix.
\end{enumerate}

An operational conclusion follows: \textbf{before spending on rarefied-gas simulation, spend on the design decisions that make it unnecessary.} The only case in which the bead is not enough, the thinned panel seen edge-on, is the one the fourth decision avoids. None of the four, however, touches the open door. They move a design away from the expensive questions of rarefaction and lock-in, not away from the question of how much the atmosphere damps it.

\hypertarget{what-the-analysis-settles-and-what-it-leaves-open}{%
\subsubsection{What the analysis settles, and what it leaves open}\label{what-the-analysis-settles-and-what-it-leaves-open}}

\begin{figure}
\hypertarget{fig:actions}{%
\centering
\includegraphics[width=1\textwidth,height=\textheight]{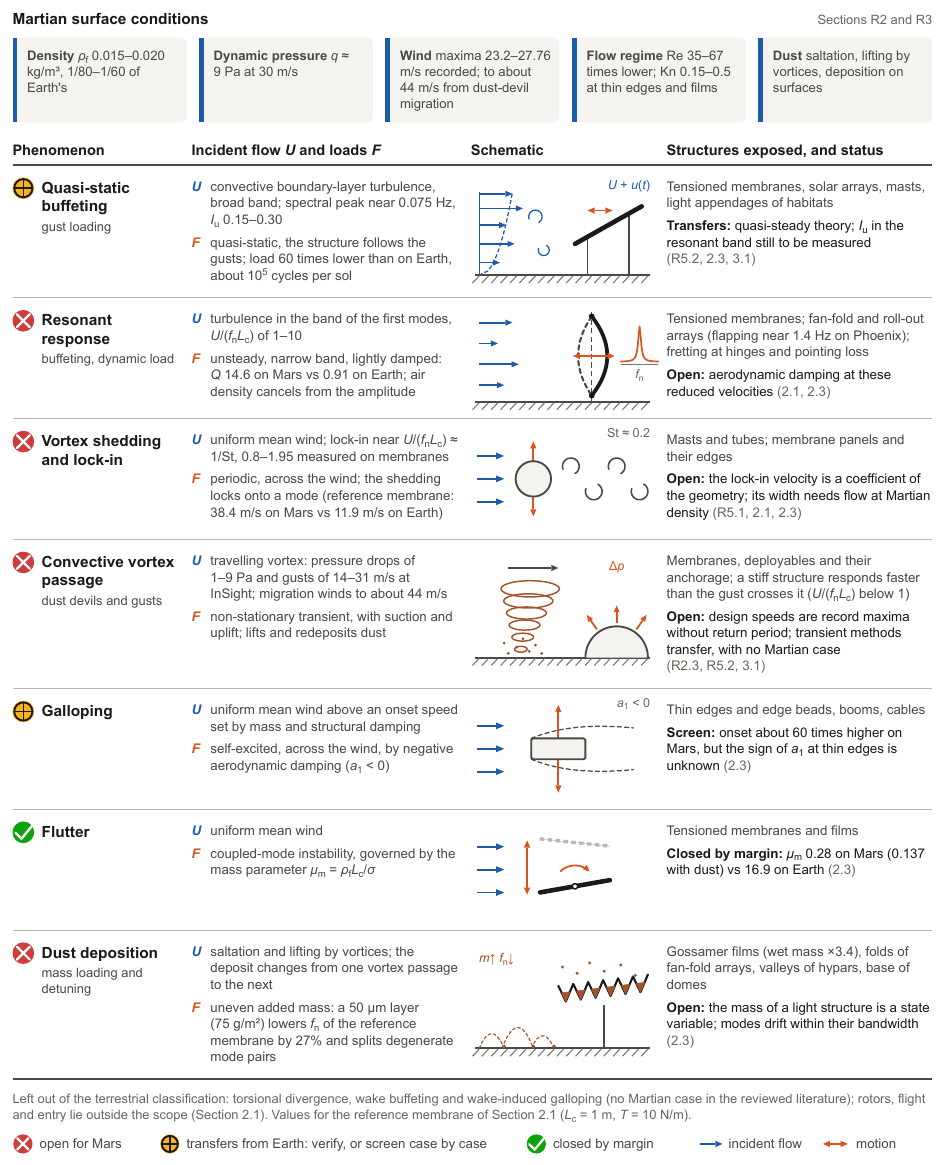}
\caption{Wind actions on Martian surface structures, after the terrestrial classification of Meseguer et al.: for each phenomenon, the incident flow (\emph{U}) and the loads (\emph{F}) on Mars, the structures exposed, and the status for Mars, marked as open, transferable from Earth with verification or screening, or closed by a margin. Values are those of the sections indicated; membrane values refer to the reference membrane of Section 2.1. Section numbers prefixed with R refer to the companion review.}\label{fig:actions}
}
\end{figure}

Figure~\ref{fig:actions} gathers the results of Sections 2.1--2.3 in the format of the classical classification of wind actions on civil structures \citep{meseguer_aerodinamica_2001}: for each action, the incident flow and the loads it produces on Mars, the structures it reaches and the status in which the analysis leaves it. Of the seven actions retained, flutter is closed by a margin; quasi-static buffeting is carried by terrestrial quasi-steady theory once the turbulence intensity in the resonant band is measured, and galloping calls for screening of each section; the resonant response, lock-in, the passage of convective vortices and dust deposition remain open. The terrestrial classification also lists torsional divergence, wake buffeting and wake-induced galloping, which the figure leaves out for lack of a Martian case.

The items that the analysis shows to be cheap, the four design decisions, a coupon test of the loss factor and the reanalysis of existing records, cost a small fraction of a single deployment-qualification campaign. They settle the question for structures well outside the class and, for those inside it, narrow what the expensive items must answer: a rarefied campaign only for geometries that cannot avoid thin edges, and a coupled campaign in Martian-density flow that no design decision removes, because it tests the analysis itself.

In one sentence: the dimensional analysis does not solve Martian aeroelasticity, but it reduces an open problem to two cheap measurements, four free design decisions, one standard simulation, one tribological experiment, and one question that it can pose but not close: how much a Martian atmosphere damps a light structure at the reduced velocities at which it resonates. The structures for which that reduction matters, and for which the remaining uncertainty is greatest, are the membranes and light flexible structures that a sustained human presence on Mars will require.

\hypertarget{towards-a-martian-wind-engineering-framework}{%
\section{Towards a Martian Wind-Engineering Framework}\label{towards-a-martian-wind-engineering-framework}}

\hypertarget{from-atmospheric-science-to-design-loads-the-translational-gap}{%
\subsection{From Atmospheric Science to Design Loads: The Translational Gap}\label{from-atmospheric-science-to-design-loads-the-translational-gap}}

\begin{figure}
\hypertarget{fig:chain}{%
\centering
\includegraphics[width=1\textwidth,height=\textheight]{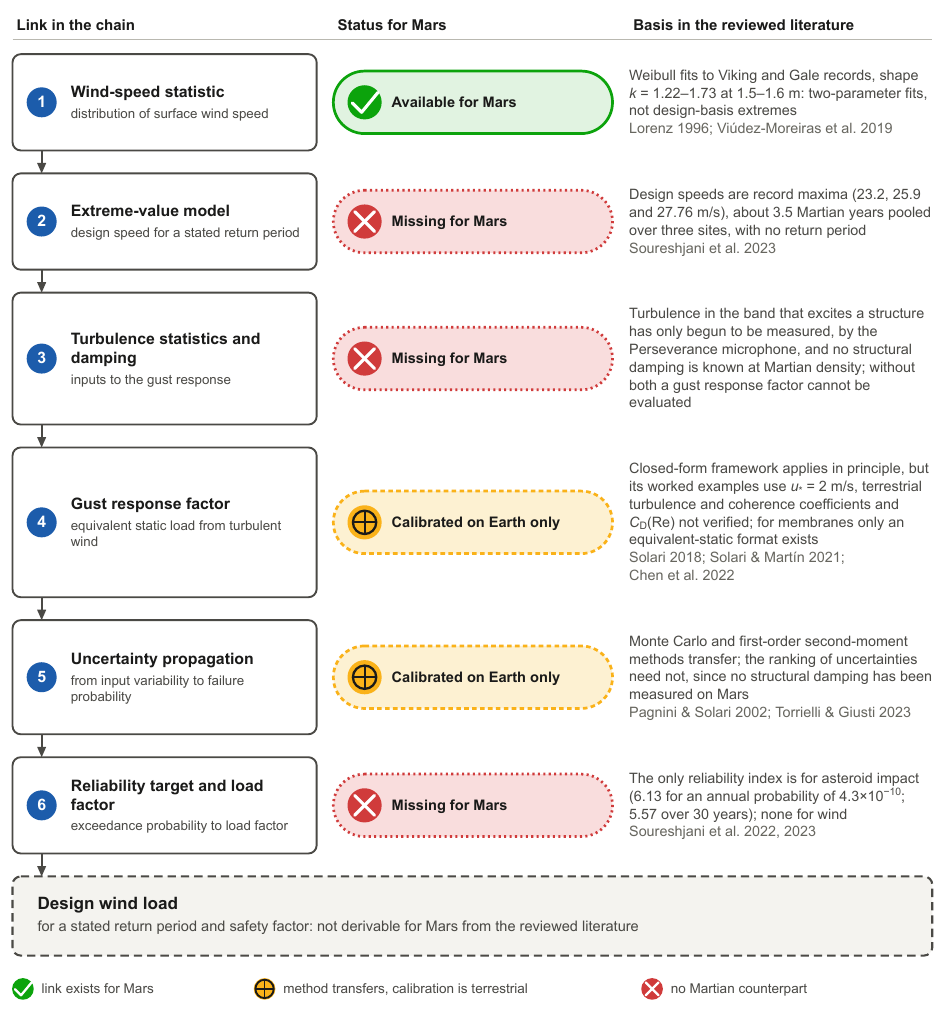}
\caption{Chain from a wind-speed statistic to a design wind load, and the status of each link for Mars, condensed from the link-by-link compilation of the companion review.}\label{fig:chain}
}
\end{figure}

The chain that turns a wind statistic into a design load is reviewed link by link in the companion review, which compiles the wind statistics, load formats and design parameters reported for Mars and sorts the links into those that Mars already supplies, those known only for terrestrial conditions, and those that are missing \citep[Sec. 6]{companion_review}. Figure~\ref{fig:chain} summarizes the status of the links, and three findings of that review bear directly on the analysis of Section 2.

The first is that no design wind exists. The speeds used in Martian structural design are record maxima, 25.9 m/s at Viking 1, 23.2 m/s at Viking 2 and 27.76 m/s at InSight, pooled from about 3.5 Martian years at three sites and combined as a worst case without return period, gust factor or safety factor \citep{soureshjani_martian_2023}, and the shell studies follow the same practice with 25.9 and 30 m/s \citep{soureshjani_martian_2022, janabadi_structural_2025}. The available Weibull fits, with shape parameters of 1.22--1.73 at 1.5--1.6 m \citep{lorenz_martian_1996, viudez-moreiras_gale_2019-1}, describe the body of the distribution rather than its extremes, and terrestrial basic speeds are 10 min means at 10 m \citep{torrielli_uncertainties_2023}. Indirect orbital tracking of dust-devil migration reaches \textasciitilde44 m/s \citep{bickel_dust_2025}, well above these lander records, but as a vortex translation speed and not a wind at a stated height, which is why Section 2.2 uses it only as the upper end of a design envelope.

The second is that the terrestrial load formats transfer while their calibration does not \citep[Sec. 6.2]{companion_review}. Gust response factors, equivalent static loads and the propagation of uncertainty into a failure probability do not depend on the atmosphere, but they assume quasi-steady loading without vortex shedding and take terrestrial turbulence, force coefficients, friction velocity and damping as inputs, and even the ranking of uncertainties need not survive the transfer: in a terrestrial design format the measured damping moved the failure probability by about 10\% and the aerodynamic coefficient negligibly \citep{torrielli_uncertainties_2023}, and on Mars neither has been measured.

The third is that for light flexible structures the chain is weaker still, since the gust is prescribed rather than drawn from a statistic and the only design format was regressed for large air-supported membranes in terrestrial air \citep[Sec. 6.2]{companion_review}. The analysis of Section 2 shows which links govern such a structure. At its operating point under mean wind it buffets with an amplitude set by the turbulence intensity (Section 2.1), so its response needs the turbulence statistics in the band that excites it, which the Perseverance microphone has only begun to supply \citep{stott_wind_2023, stott_dissipation_2026}, as well as a design speed; its resonant part is limited by an aerodynamic damping that has not been measured (Section 2.3); and the failure mode that sizes it is wear at hinges rather than stress (Section 2.3).

The pieces therefore exist but do not connect (Figure~\ref{fig:chain}). Wind is negligible for pressurized shells \citep[Sec. 4.1]{companion_review}, and that conclusion cannot be extended to light, unpressurized elements \citep[Secs. 4.2, 5.3]{companion_review} until the chain is closed, although Section 2 reaches verdicts by mechanism for them that do not depend on it.

\hypertarget{pioneering-a-martian-building-code}{%
\subsection{Pioneering a Martian Building Code}\label{pioneering-a-martian-building-code}}

A Martian building code would inherit the terrestrial format but not the terrestrial hierarchy of loads, and the design parameters of the reviewed habitat studies on which it would build are compiled in the companion review \citep[Sec. 6.3]{companion_review}. Pressurization, not wind, governs the shell, since the wind loads computed so far lie orders of magnitude below the pressure difference \citep[Sec. 4.1]{companion_review}, and the governing action is therefore a pressure-vessel load. It is also a design choice: the concepts collected by Caiazzo et al. \citep{caiazzo_structures_2026} operate at 17.2--62 kPa against an optimum quoted at 101 kPa.

Regolith cover offsets only part of that action. With the bulk density of 1650 ± 350 kg/m³ and gravity of 3.72 m/s² tabulated by Caiazzo et al. \citep{caiazzo_structures_2026}, a simple estimate gives about 6 kPa per meter of cover. The 1 m that Rossi et al. \citep{rossi_computational_2024} adopt for radiation shielding would balance about 6\% of 101 kPa, and the 2.5 m that Benaroya et al. \citep{benaroya_engineering_2002} require on the Moon, probably conservative for Mars because its atmosphere attenuates part of the radiation, about 15\%. Anchorage against uplift, rather than bearing capacity, would then govern the foundation, and none of the works reviewed in the companion paper sizes it.

What terrestrial practice does supply is the limit-state format, already borrowed piecemeal and with parameters that span a factor of about five: a structural safety factor of 1.25 with EN 1990 deflection limits \citep{rossi_computational_2024} against factors of 3 to 6 \citep{caiazzo_structures_2026}, and a reliability target fixed by analogy with aerospace elements on the only index available, that of asteroid impact \citep{soureshjani_martian_2023}. Exceedance probability scales with design life, which no program has fixed \citep{cohen_first_2015, wu_comprehensive_2024}, so partial factors cannot be calibrated before it is.

Two further design situations lack a terrestrial counterpart \citep[Sec. 6.3]{companion_review}. Launch and landing fix geometry and mass before any site load does, and dust acts on function more than on strength: the 35 m/s that wind needs to remove deposited dust exceeds almost every lander-recorded maximum \citep{landis_mars_1998}, though orbital tracking of dust-devil migration reaches \textasciitilde44 m/s \citep{bickel_dust_2025}. For exposed elements the format transfers but the aerodynamic inputs do not.

These dependencies fix the order in which a code can be built, which the companion review derives from the same literature \citep[Sec. 6.3]{companion_review}: design life before any load target, and partial factors only after everything else, since set earlier they would calibrate the present spread of 1.25 to 6 (Section 4.2). The analysis of Section 2 adds what the closing of the wind chain of Section 3.1 needs for light flexible structures: force coefficients at the Martian \(\mathrm{Re}\), criteria expressed in the dimensionless groups of Section 2.1 rather than in terrestrially calibrated numbers, class membership read from \(Mf_n\) (Section 2.2), and wear rather than stress as the sizing failure mode (Section 2.3).

\hypertarget{conclusion-and-research-roadmap}{%
\section{Conclusion and Research Roadmap}\label{conclusion-and-research-roadmap}}

\hypertarget{summary-of-findings-and-key-disconnects}{%
\subsection{Summary of Findings and Key Disconnects}\label{summary-of-findings-and-key-disconnects}}

Two premises, established in the companion review \citep{companion_review} and summarized in Section 1, carry the analysis: pressurization, not wind, sizes a habitat shell, although the design pressure is itself a choice spanning 17.2--101 kPa (Section 3.2); and surface wind is a continuum, incompressible problem (\(\mathrm{M}\lesssim0.13\), \(\mathrm{Kn}\approx10^{-5}\) for a 1 m body) at Reynolds numbers 35--40 times lower than on Earth, with rarefaction confined to thin edges, films and sensing elements. The analysis adds a third: terrestrial aeroelastic evidence transfers as mechanism, not magnitude. The structural groups are the same on both planets while \(M_R\) and \(\mathrm{Ca}_f\) fall 60-fold, and because air density cancels from the resonant amplitude, a 60-fold weaker load yields a response only 2.3--4 times smaller as the quality factor \(Q\) rises from 0.91 to 14.6 (Section 2.1).

For the structures at risk, the analysis goes beyond scaling and reaches verdicts by mechanism. A structure belongs to the problem only if the atmosphere, not the material, sets its damping, that is, if its wet areal mass times natural frequency lies below 0.88--5.73 kg Hz/m² (Section 2.2), a criterion built from two numbers that a designer already has and one coefficient that nobody has yet measured. The rigid hardware flown to Mars lies 13--21 times outside, whereas the fan-fold solar arrays of Phoenix and InSight, membranes, gossamer blankets and roll-out wings lie inside, so the structures of greatest interest are also those of greatest uncertainty. Martian wind cannot fatigue a tensioned membrane in tension: the alternating stress is the dynamic pressure times the slenderness, at most 62 kPa against an ultimate strength of 231 MPa, and the fatigue comparison favors Mars over Earth by a factor of 29--890. What survives is displacement-driven wear: fretting at hinges and joints, about 27 km of sliding at a 5 mm hinge in ten years, the one mechanism in which Mars is worse than Earth (2.4 times), with an edge misalignment of 5--12\% of an X-band antenna beamwidth. Flutter is where the thin atmosphere does buy safety, with a mass parameter \(\mu_m\) of 0.28 against 16.9 on Earth, and galloping onset is protected only in scale (Section 2.3). These verdicts hold for membranes tensioned and fixed along their whole perimeter, whereas slender elements in bending keep a fatigue margin of only about 5, and once mean-wind stiffening is included the reference membrane buffets at 0.9--2.0 mm rather than resonating (Section 2.1).

Two disconnects documented in the companion review bound what the analysis can deliver \citep[Sec. 7.1]{companion_review}. Atmospheric science does not yet supply design-basis wind statistics: models diverge by nearly a factor of two on near-surface wind at a single site \citep{newman_multi-model_2021}, and the design speeds of 23.2, 25.9 and 27.76 m/s are record maxima without gust factor or wind safety factor (Section 3.1). And every flexible-structure validation uses terrestrial air: the only coupled validation motivated by Mars is a decelerator test in a gas about 85 times denser than the Martian surface, at \(\mathrm{M}\) = 0.3, with fitted moduli that differ by 40\% between two groups \citep{saha_fluid-structure_2023, fujita_fluidstructure_2025}.

Read against one another, the analysis and its inputs also leave tensions open. The turbulence intensity in the resonant band, which sets the buffeting amplitude of Section 2.1, is assumed at 0.15--0.30 until the Perseverance microphone record is reanalyzed (Section 2.3). The 5--44 m/s envelope of Section 2.2 takes its upper end from dust-devil translation speeds that are not winds at a stated height (Section 3.1). The 35 m/s that wind needs to remove deposited dust exceeds almost every lander-recorded maximum (Section 3.2), although vortices drive surface change at InSight \citep{charalambous_vortex-dominated_2021}. And two inputs inherited from the habitat literature, 5.42 Pa against about 9 Pa at 30 m/s and a 630 Pa wind load, remain unreconciled \citep[Sec. 7.1]{companion_review}.

Two kinds of conclusion must be kept apart. The analysis supports no quantitative wind design load and no absolute response amplitude for a light flexible structure: the 2.3--4-fold response ratio is a scaling result, the linear model overstates absolute amplitude about 60-fold (Section 2.1), and class membership turns on a loss factor \(\tan\delta\) and on an aerodynamic damping coefficient, neither measured under Martian conditions (Sections 2.2, 2.3). The verdicts by mechanism do not wait for these: the fatigue and stability verdicts rest on margins of orders of magnitude, and the wear verdict identifies the failure mode a design must be checked against, though not its rate. Flight heritage does not compensate for the missing numbers, because the two fan-fold arrays inside the class have no measured loss factor and, for InSight, no measured array mode. Section 4.2 orders the closures by dependency.

\hypertarget{a-research-roadmap-for-the-next-decade}{%
\subsection{A Research Roadmap for the Next Decade}\label{a-research-roadmap-for-the-next-decade}}

\begin{figure}
\hypertarget{fig:roadmap}{%
\centering
\includegraphics[width=1\textwidth,height=\textheight]{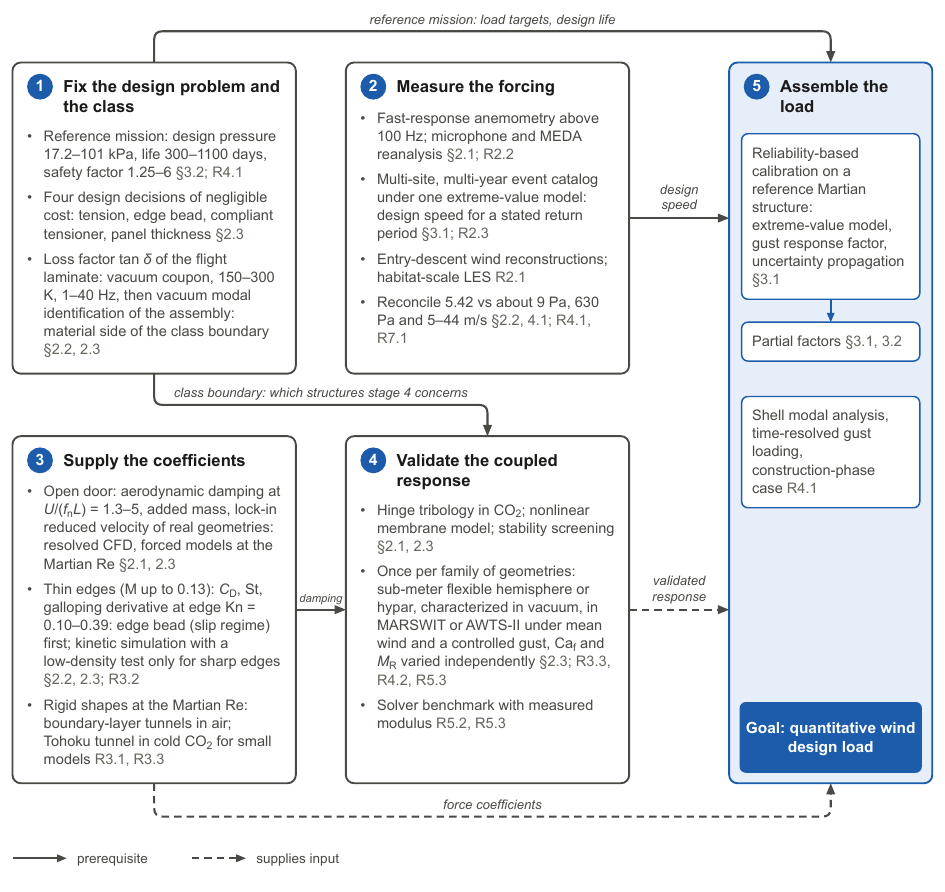}
\caption{Dependency graph of the five research stages. Solid arrows are prerequisites; dashed arrows mark inputs. Section numbers prefixed with R refer to the companion review.}\label{fig:roadmap}
}
\end{figure}

The gaps identified in the companion review \citep[Sec. 7.2]{companion_review} and in Sections 2 and 3 do not close at the same cost, and several depend on others, so the closures below follow the dependency order of Figure~\ref{fig:roadmap}: costly experiments are worth commissioning only once cheaper results have fixed what they must test. The roadmap concerns light flexible structures and the load chain that serves them; the rigid hardware flown so far lies outside the class of Section 2.2 and does not need it.

\textbf{Stage 1: fix the design problem and the class.} Concepts span design pressures of 17.2--101 kPa, mission durations of 300--1100 days, and safety factors of 1.25--6, so an agreed reference mission must precede any load target; it also sets the cover thickness on which the uplift and anchorage of buried shells depend (Section 3.2). For light flexible structures, the four design decisions of Section 2.3 remove most of what would otherwise have to be investigated, and what remains to be fixed is the class boundary: a vacuum coupon of the flight laminate and vacuum modal identification of the assembly turn its material side into a number (Sections 2.2, 2.3), while its aerodynamic side comes from Stages 3 and 4. A structure outside the band by a factor of 3 or more at its unfavorable end is governed by its material and needs no aeroelastic model, as does the rigid hardware flown so far.

\textbf{Stage 2: measure the forcing.} No lander has carried a fast-response anemometer, and the Monin--Obukhov closure used to infer friction velocity does not fully close for Mars \citep{stott_dissipation_2026}. A dedicated sensor sampling above 100 Hz is therefore needed; meanwhile, the reanalysis of the Perseverance microphone and MEDA records has to deliver the turbulence intensity in the resonant band, which sets the buffeting amplitude, the edge slope and the fretting (Sections 2.1, 2.3). A multi-site, multi-year catalog of vortex, gust-front, and synoptic events under one extreme-value model must then replace record maxima of 23.2--27.76 m/s with a design speed for a stated return period (Section 3.1), and repeated entry-descent wind reconstructions with habitat-scale large-eddy simulation must narrow the spread of near-surface wind between models \citep{newman_multi-model_2021}. Three inputs need reconciling first: 5.42 Pa in the habitat CFD against about 9 Pa at 0.020 kg/m³ and 30 m/s, the 630 Pa outlier \citep[Sec. 7.1]{companion_review}, and the upper end of the 5--44 m/s envelope (Section 4.1).

\textbf{Stage 3: supply the coefficients.} The coefficient on which Section 2 rests most heavily belongs to this stage: the aerodynamic damping of a light structure at the reduced velocities of 1.3--5 at which it resonates, together with the added mass and the reduced velocity of lock-in of the real geometry (Section 2.3). Its linear part is a property of the flow, independent of the mass of the structure, so resolved CFD and models forced to oscillate at the Martian Reynolds number can supply it for flat, domed and saddle-shaped membranes. For thin edges, a 250 µm bead brings a membrane edge into the slip regime, within reach of continuum CFD with slip conditions (Section 2.2); kinetic simulation of CO\(_2\) flow at \(\mathrm{M} \le 0.1\), anchored by a low-density test, is needed only for sharp edges or semi-rigid panels thinner than about 300 µm, and would also supply \(C_D(\mathrm{Kn})\), \(\mathrm{St}(\mathrm{Kn})\) and the galloping derivative at edge \(\mathrm{Kn}\) = 0.10--0.39 (Section 2.3). Rigid-body coefficients come more cheaply still. None has yet been measured for a wind-engineering shape at the Martian Reynolds number of \(10^2\)--\(10^6\) \citep[Sec. 3.1]{companion_review}, which is that of an ordinary terrestrial model test, so conventional boundary-layer tunnels with controlled turbulence intensity and surface roughness can supply them, and the Tohoku low-pressure tunnel \citep{anyoji_development_2009}, once run in cold CO\(_2\), can check small rigid models at Martian density \citep[Secs. 3.1, 3.3]{companion_review}.

\textbf{Stage 4: validate the coupled response.} The flexible-model tests in low-density CO\(_2\) that the companion review calls for \citep[Secs. 3.3, 4.2, 5.3]{companion_review} are needed not for each design, which Stage 1 largely places, but once for each family of geometries, as the test of the premises of the analysis (Section 2.3); Stages 1 and 3 fix what they must measure and what they can skip. MARSWIT and AWTS-II \citep{holstein-rathlou_environmental_2014} could host a sub-meter flexible hemisphere or hypar, characterized first in vacuum, under mean wind plus a controlled gust, varying \(\mathrm{Ca}_f\) and \(M_R\) independently (which, since \(\mathrm{Ca}_f = M_R \mathrm{Ca}_s\), requires varying \(\mathrm{Ca}_s\) too). A solver benchmark with an independently measured modulus would follow, because the fitted aeroshell moduli of 700 and 500 MPa were obtained in air about 85 times denser than the Martian surface \citep{saha_fluid-structure_2023, fujita_fluidstructure_2025}. For each design inside the class, the item that cannot be avoided is hinge tribology in CO\(_2\), the test of the failure mode that sizes these structures, with the geometrically nonlinear membrane model and stability screening alongside (Section 2.3).

\textbf{Stage 5: assemble the load.} Reliability-based calibration on a reference Martian structure, combining the extreme-value model, a gust response factor, and uncertainty propagation (Section 3.1), precedes partial factors (Sections 3.1, 3.2). Shell modal analysis, time-resolved gust loading, and a construction-phase case with measured interlayer strength follow from the stage 2 design speed \citep[Sec. 4.1]{companion_review}.

Until stages 1 and 2 close, Section 4.1 stands: its verdicts by mechanism hold (no tension fatigue of tensioned membranes, fretting as the sizing failure mode, flutter protected by the thin atmosphere), but no quantitative wind design load and no absolute response of a light flexible structure can be drawn.

\bibliographystyle{unsrtnat}
\bibliography{references-article}

\end{document}